\documentclass[twocolumn]{aastex702}

\usepackage{amsmath}
\usepackage{booktabs}   % for \toprule, \midrule, \bottomrule
\usepackage{subcaption}
\usepackage{enumitem}
\usepackage[T1]{fontenc}
\usepackage{multirow}

\newcommand{\fEdd}{f_{\mathrm{Edd}}}  %  Eddington ratio

\begin{document}

\title{Beyond M87* and Sgr A*: Recovering Accretion States and Spins of Low-Luminosity AGN from Horizon-Scale Polarimetry}

\correspondingauthor{Carl Audric Guia}
\email{cgguia@college.harvard.edu}

\author[0009-0009-7258-1637]{Carl Audric Guia}
\affiliation{Center for Astrophysics $|$ Harvard \& Smithsonian, 60 Garden Street, Cambridge, MA 02138, USA}
\affiliation{Black Hole Initiative, Harvard University, 20 Garden Street, Cambridge, MA 02138, USA}
\email{cgguia@college.harvard.edu}

\author[0000-0003-2914-8554]{Alexander Plavin}
\affiliation{Black Hole Initiative, Harvard University, 20 Garden Street, Cambridge, MA 02138, USA}
\affiliation{National Radio Astronomy Observatory, 1011 Lopezville Road, Socorro, NM 87801, USA}
\email{aleksandr.plavin@cfa.harvard.edu}

\author[0000-0001-5287-0452]{Angelo Ricarte}
\affiliation{Center for Astrophysics $|$ Harvard \& Smithsonian, 60 Garden Street, Cambridge, MA 02138, USA}
\affiliation{Black Hole Initiative, Harvard University, 20 Garden Street, Cambridge, MA 02138, USA}
\email{angelo.ricarte@cfa.harvard.edu}

\author[0000-0003-4143-9717]{Erandi Chavez}
\affiliation{Center for Astrophysics $|$ Harvard \& Smithsonian, 60 Garden Street, Cambridge, MA 02138, USA}
\affiliation{Black Hole Initiative, Harvard University, 20 Garden Street, Cambridge, MA 02138, USA}
\email{erandi.chavez@cfa.harvard.edu}

\author[0000-0002-7524-5219]{Tintin Nguyen}
\affiliation{Center for Astrophysics $|$ Harvard \& Smithsonian, 60 Garden Street, Cambridge, MA 02138, USA}
\affiliation{Black Hole Initiative, Harvard University, 20 Garden Street, Cambridge, MA 02138, USA}
\email{tintin.nguyen@cfa.harvard.edu}

\author[0000-0002-4120-3029]{Michael D. Johnson}
\affiliation{Center for Astrophysics $|$ Harvard \& Smithsonian, 60 Garden Street, Cambridge, MA 02138, USA}
\affiliation{Black Hole Initiative, Harvard University, 20 Garden Street, Cambridge, MA 02138, USA}
\email{mjohnson@sao.si.edu}

\begin{abstract}
The Event Horizon Telescope (EHT) has resolved polarized emission from two supermassive black holes, M87* and Sgr A*, on event-horizon scales. The proposed Black Hole Explorer (BHEX) mission would pair a space antenna with the EHT ground array, roughly tripling its angular resolution ($\lesssim 6\,\mu$as at 230\,GHz) and enabling demographic studies across a wider range of accretion conditions and geometries. We investigate how horizon-scale polarimetry probes spin and accretion physics across this population. We ray-trace general relativistic magnetohydrodynamic simulations into a library of 230\,GHz images spanning spin, accretion state (dynamically strong or weak magnetic fields), Eddington ratio, electron temperature, black hole mass, and inclination. We then train decision-tree models on the ring morphology and the azimuthal Fourier modes of the polarization to identify which features trace spin and accretion state. The accretion state is recoverable across the population, traced by the rotational symmetry of the linear polarization for face-on sources and by the Doppler-beamed intensity crescent for edge-on sources. No single observable reliably traces spin across our parameter space, but combining total-intensity ring morphology with polarization structure substantially improves inference. Which diagnostic carries the signal depends on inclination and Faraday depth: the polarization phase recovers spin where the flow is Faraday-thin, while ring morphology is more informative for most Faraday-thick sources. Because a campaign samples a turbulent flow only a few times, we quantify how recovery converges with epochs: a single epoch fixes the accretion state, while a confident spin requires averaging several epochs.
\end{abstract}

\section{Introduction} \label{sec:introduction}

The Event Horizon Telescope (EHT) has produced the first spatially resolved images of emission on event-horizon scales around two supermassive black holes: M87* in the nearby giant elliptical galaxy M87 \citep{2019ApJ...875L...1E}, and Sagittarius A* (Sgr A*) at the center of the Milky Way \citep{2022ApJ...930L..12E}. These two sources are both low-luminosity active galactic nuclei (LLAGN) with strong, ordered magnetic fields consistent with a magnetically arrested disk (MAD) \citep{2003PASJ...55L..69N}. M87* is viewed $\approx17^\circ$ from its jet axis \citep{2021ApJ...910L..13E}, and models for Sgr A* favor a low to moderate inclination of $\lesssim 45^\circ$ \citep{2024ApJ...964L..26E, 2022A&A...665L...6W, 2025A&A...696A..10A, 2024A&A...688L..12V}. Each of their images displays the bright ring of synchrotron emission encircling the central brightness depression expected for an optically thin flow around a black hole \citep{2000ApJ...528L..13F}.

The Black Hole Explorer (BHEX) is a proposed mission that would place a radio antenna in Earth orbit and correlate its recorded signals with those of the EHT ground array. This forms baselines longer than an Earth diameter, sharpening the horizon-scale angular resolution beyond the reach of the current EHT: from $\sim20\,\mu$as to $\lesssim6\,\mu$as at 230\,GHz \citep{2024SPIE13092E..2DJ}. The resolution gained by such an array would bring many additional supermassive black holes within reach; several research groups \citep[e.g.,][]{2025ApJ...985...41Z, 2026PASP..138i4102A,2024evn..conf...75N} identify on the order of a dozen promising targets that are predicted to accrete at higher Eddington ratios than M87* and Sgr A* and to be viewed across a range of inclinations. In addition, they predict that the resolved linear-polarization structure evolves substantially with Eddington ratio, with greater evolution at larger inclinations. This complicates spin inference for inclined sources, especially as our current physical picture of horizon-scale accretion is limited to a narrow corner of parameter space. How much of that picture survives for sources that are fainter, more inclined, and physically diverse is not obvious. The scientific objective then shifts from imaging individual black holes to inferring the physical parameters of black holes as a population. In particular, measuring accretion state and spin across diverse sources would test whether the strongly magnetized flows inferred for M87* and Sgr A* are typical of LLAGN. Such measurements would also constrain how magnetic flux and black hole spin power relativistic jets \citep{1977MNRAS.179..433B, 2011MNRAS.418L..79T}. Furthermore, spin demographics would encode how supermassive black holes grow, because gas accretion and mergers of different mass ratios can spin black holes up or down to varying degrees \citep{2025ApJ...980..136R, 2005ApJ...620...69V}.

Polarimetric imaging has so far proven informative in understanding the magnetic fields near the horizon of M87* and Sgr A* \citep{2026ApJ...997..113W,2021ApJ...910L..12E,2021ApJ...910L..13E,2024ApJ...964L..26E}. Since the ring emission is synchrotron radiation, its linear polarization---in the absence of relativistic and radiative transfer propagation effects---is oriented perpendicular to the magnetic field threading the emitting plasma as projected on the sky. A spatially resolved map of the electric-vector position angle (EVPA) therefore traces the near-horizon magnetic-field geometry directly. For M87*, the resolved polarization, as determined by EVPA, forms an ordered, azimuthal pattern that is reproduced by general relativistic magnetohydrodynamic (GRMHD) models of MADs \citep{2021ApJ...910L..12E,2021ApJ...910L..13E}. Interpreting the data relies on extracting observed image features and comparing them with those predicted by the libraries of GRMHD simulations to infer properties of the underlying system.

 The dominant azimuthal structure of the resolved polarization may be summarized by the complex coefficient $\beta_2$ (see \S\ref{sec:diagnostics}), the second Fourier mode of the linear polarization around the ring \citep{2020ApJ...894..156P}. Its magnitude $|\beta_2|$ measures the rotational symmetry of the EVPA pattern. In M87*, the strong, ordered field of a MAD system produces the observed rotationally symmetric EVPA pattern, so $|\beta_2|$ constrains the accretion state. On the other hand, its phase $\angle\beta_2$ measures how wound the EVPA pattern is, e.g., radial, spiral, or azimuthal \citep{2020ApJ...894..156P}. \citet{2026ApJ...997..113W} show, across GRMHD simulations and analytic magnetosphere models, that  $\angle\beta_2$ depends systematically on black hole spin (see also \citealt{2023ApJ...950...38E, 2023ApJ...958...65C, 2026ApJ..1010...25B,2023Galax..11....6R}). This is because frame dragging winds the near-horizon field into an increasingly radial polarization pattern. Therefore, for M87*-like systems, $|\beta_2|$ and $\angle\beta_2$ are diagnostics of the accretion state and spin, respectively: two parameters of great interest. 

However, the dependence of $\beta_2$ on spin and accretion state could vary substantially beyond the parameter space represented by M87* and Sgr A*. The $|\beta_2|$ state classification was calibrated at a single mass, a nearly face-on inclination, and with a set of observational cuts tuned to M87* \citep{2020ApJ...894..156P}. The spin--$\angle\beta_2$ relation is also conditional: \citet{2026ApJ...997..113W} show that $\angle\beta_2$ is degenerate with the plasma magnetization and sensitive to Faraday rotation. Hence, a robust spin reading requires those effects to be controlled. Furthermore,  \citet{2025ApJ...985...41Z} find that, at fixed spin, $\angle\beta_2$ shifts by more than $100^\circ$ with Eddington ratio for an inclined ($i=50^\circ$) view. This shift is only $\sim30^\circ$ for an M87*-like source, so a spin--$\angle\beta_2$ relation calibrated at one accretion rate need not hold at another.
Many BHEX targets are predicted to be both more inclined and more rapidly accreting than M87*, a regime in which diagnostics based on $\beta_2$ may not be reliable.

A prior effort to build new inference tools was led by \citet{2023MNRAS.520.4867Q}, who trained a random forest on hand-picked observables derived from polarimetric imaging, including $\beta$-mode amplitudes and phases. These observables were calculated from a large GRMHD library of M87* and Sgr A* and were used to infer spin, inclination, electron temperature, and magnetic-field polarity. For M87*, they favored retrograde models with high ion-to-electron temperature ratios. However, the study considered only MAD models and evaluated its main results on later snapshots of the same simulations used for training, with a cross-library check on an independent GRMHD library. More recently, \citet{2025A&A...698A..62J} trained Bayesian neural networks on synthetic polarized observations of a GRMHD library assuming the 2017 EHT array. When applied to the 2017 EHT M87* observations, they inferred a magnetically arrested, retrograde flow ($a_*$ between $-0.5$ and $-0.94$) with a large ion-to-electron-temperature ratio, in agreement with \citet{2023MNRAS.520.4867Q}, as well as a high-spin and prograde flow for Sgr A*. The approaches of \citet{2023MNRAS.520.4867Q} and \citet{2025A&A...698A..62J} use flexible, but largely difficult-to-interpret black-box models focused on the primary EHT targets: M87* and Sgr A*.

In this work, we develop a systematic, physically interpretable inference pipeline applicable across the full BHEX target population, which spans a range of inclinations, masses, accretion rates, and both MAD and SANE systems.  The remainder of this paper is organized as follows: Section~\ref{sec:methods} reviews the polarimetric and ring-geometry diagnostics. It also describes the GRMHD library, the imaging and time-averaging pipeline, the observables, and the models. Section~\ref{sec:results} presents the recoverability of accretion state and spin, how that recovery converges with the number of observing epochs, and the validation test on M87*. Finally, Section~\ref{sec:discussion} discusses limitations and interpretations.

\section{Methods} \label{sec:methods}

We ray-trace a library of GRMHD simulations spanning a range of inclinations, masses, accretion rates, and both MAD and SANE systems to represent the BHEX population (\S\ref{sec:imagegen}). From each ray-traced simulation, we produce a time-averaged image from which we calculate a set of image-based observables (\S\ref{sec:analysis}). We then train gradient-boosted tree models to map these observables to physical parameters, primarily accretion states and spins (\S\ref{sec:cv}). Tree ensembles suit observables that are heterogeneous in scale and units;  \citet{2026arXiv260326777T} make the same choice, recovering
spin and inclination using interpretable total-intensity features extracted from forecasted image dynamics.

\subsection{Diagnostics} \label{sec:diagnostics}

The emitted electric vector position angle (EVPA) from synchrotron radiation is oriented perpendicular to the local projected magnetic field \citep{2026ApJ...997..113W,1996ApJ...465..327M}. To quantify this polarization structure, \citet{2020ApJ...894..156P} introduced the complex coefficients $\beta_m$, the azimuthal Fourier modes of the linear polarization around the ring:
\begin{equation}\label{eq:beta}
    \beta_m = \frac{1}{I_\mathrm{ann}} \int_{\rho_\mathrm{min}}^{\rho_\mathrm{max}}\!\!\int_0^{2\pi} P(\rho,\varphi)\, e^{-i m \varphi}\, \rho \, d\rho \, d\varphi,
\end{equation}

\begin{equation}  
    I_\mathrm{ann} = \int_{\rho_\mathrm{min}}^{\rho_\mathrm{max}}\!\!\int_0^{2\pi} I(\rho,\varphi)\, \rho \, d\rho \, d\varphi,
\end{equation}
where $P = Q + iU$ is the complex linear polarization and $(\rho,\varphi)$ are polar
coordinates in the image plane: $\rho$ is the angular radius from the image center and
$\varphi$ is the position angle measured east of north, following
\citet{2020ApJ...894..156P}. The normalization $I_\mathrm{ann}$ is the total intensity in the annulus
$\rho_\mathrm{min} \le \rho \le \rho_\mathrm{max}$. In practice, we integrate over the full field of view ($\rho_\mathrm{min}=0$ and
$\rho_\mathrm{max}$ exceeding the image half-width), so $I_\mathrm{ann}$ is the image-integrated Stokes $I$ and $\beta_0$ is the complex net linear-polarization fraction.\footnote{The EHT instead integrates to $\rho_\mathrm{max}=45\,\mu$as about the fitted ring center.
For a ring-dominated image, the two agree closely, but the comparison in
\S\ref{sec:M87validation} is not exact. The difference is largest
for the extended, high-$\fEdd$ models.} A phase $\angle\beta_2=0^\circ$ corresponds to a radial EVPA pattern, while $\angle\beta_2=\pm180^\circ$ corresponds to an azimuthal pattern. Intermediate values may represent left- or right-handed spirals.

The resolved image also carries information beyond its polarization: the total-intensity structure of the ring. This includes its radius, width, ellipticity, and brightness asymmetry as complementary probes of the underlying physics. Using the \texttt{VIDA.jl} framework \citep{2022ApJ...925..122T} and the model library of \texttt{Comrade.jl} \citep{2022JOSS....7.4457T}, we characterize the ring morphology by fitting each image with a floored $m$-ring (Appendix~\ref{app:obsvector}), whose azimuthal brightness profile is expanded to second order,
\begin{equation}\label{eq:mring}
    I_\mathrm{ring}(\varphi) \propto 1 + 2\sum_{m=1}^{2}\mathrm{Re}\!\left[I_{bm}\,e^{im\varphi}\right].
\end{equation}
The complex coefficients
\begin{equation}\label{eq:Ibm}
    I_{bm} = \frac{\oint I_\mathrm{ring}(\varphi)\,e^{-im\varphi}\,d\varphi}{\oint I_\mathrm{ring}(\varphi)\,d\varphi}
\end{equation}
are the azimuthal Fourier modes of the total-intensity ring, normalized by its mean brightness, analogous to the polarimetric $\beta_m$ of Equation~\eqref{eq:beta}. The azimuth $\varphi$ is measured in the same way. Similar to $\beta_m$, $|I_{bm}|$ gives the strength of each mode, while $\angle I_{bm}$ gives its orientation. The $m=1$ mode $I_{b1}$ describes the crescent-like brightness asymmetry. The amplitude $|I_{b1}|$ sets its strength, and the brightness peak lies at $\varphi = -\angle I_{b1}$. This is a useful probe of observer inclination for a ring dominated by relativistic Doppler beaming \citep{2022ApJ...924...46M}. The $m=2$ mode $I_{b2}$ measures the quadrupolar structure.

Together, the polarimetric $\beta$ modes and the total-intensity ring coefficients form the core of the observable vector we use to recover physical black hole parameters. We retain the polarimetric modes up to $m=2$, which is a conservative cap given the analysis resolution (\S\ref{sec:realistic}).

\subsection{Image generation} \label{sec:imagegen}
\begin{deluxetable*}{lllcl}
\tabletypesize{\footnotesize}
\tablecaption{Parameter grid of the image library.\label{tab:grid}}
\tablehead{\colhead{Origin} & \colhead{Parameter} & \colhead{Symbol} &
           \colhead{$N$} & \colhead{Values}}
\startdata
\multirow{2}{2.2cm}{Intrinsic to the GRMHD flow}
 & Accretion state & \nodata            & 2 & MAD, SANE \\
 & Spin            & $a_*$              & 9 & $-0.9,\,-0.7,\,-0.5,\,-0.3,\,0,\,0.3,\,0.5,\,0.7,\,0.9$ \\
\hline
\multirow{4}{2.2cm}{Imposed in post-processing (\texttt{ipole})}
 & Electron heating & $R_\mathrm{high}$      & 4 & $1,\,10,\,40,\,160$ \\
 & Eddington ratio  & $\fEdd$       & 7 & $5.6\times10^{-9}, 1.7\times10^{-8}, 5.6\times10^{-8}, 1.7\times10^{-7}, 5.6\times10^{-7}, 1.7\times10^{-6}, 5.6\times10^{-6}$ \\
 & Mass             & $M_\mathrm{BH}/M_\odot$ & 5 & $4\times10^{6},\,4\times10^{7},\,4\times10^{8},\,4\times10^{9},\,6.2\times10^{9}$ \\
 & Inclination      & $i$                    & 4 & $17^\circ,\,50^\circ,\,70^\circ,\,163^\circ$ \\
\enddata
\tablecomments{$R_\mathrm{low}=1$ is held fixed; the mass axis holds the ring's angular size fixed via $D\propto M_\mathrm{BH}$ (see text). The grid is $2\times9\times4\times7\times5\times4 = 10{,}080$ combinations. Each $\fEdd$ value listed is the median of a range spanning $0.123$ dex, with the spread introduced
by the spin dependence of the accretion-rate correction (see the footnote in \S\ref{sec:imagegen}). The seven ranges are separated by $\approx0.5$~dex and do not overlap.}
\end{deluxetable*}

The images used for analysis are ray-traced with \texttt{ipole} \citep{2018MNRAS.475...43M} from \texttt{KORAL} \citep{2013MNRAS.429.3533S} simulations produced by  \citet{2022MNRAS.511.3795N} and \citet{2022ApJ...941L..12R}. Images are computed on a $160\times160$-pixel grid spanning a $160\,\mu$as field of view at 230\,GHz. The camera is placed at $1000\,GM/c^2$, and the thermal synchrotron emissivity of  \citet{2016MNRAS.462..115D} is used. Table~\ref{tab:grid} lists the full parameter grid; we describe its axes below.

Two axes are intrinsic to the GRMHD flow. The accretion state is either a MAD, in which strong, ordered magnetic flux accumulates and regulates accretion onto the horizon; or a standard and normal evolution (SANE) flow, in which the field is weaker and turbulent \citep{2003PASJ...55L..69N, 2012MNRAS.426.3241N}. For each state, we use simulations at nine dimensionless spins.

The remaining axes are imposed at the imaging stage.  The electron temperature is set by the $R$-$\beta$ prescription \citep{2016A&A...586A..38M}, which fixes the local ion-to-electron temperature ratio as a function of plasma $\beta$:
\begin{equation}
    \frac{T_i}{T_e} = R_\mathrm{low}\,\frac{1}{1+\beta^2} + R_\mathrm{high}\,\frac{\beta^2}{1+\beta^2}.
\end{equation}
Here the plasma $\beta \equiv P_\mathrm{gas}/P_\mathrm{mag}$ is the ratio of gas to magnetic pressure, a property of the GRMHD fluid and distinct from the polarimetric image modes $\beta_m$ defined in \S\ref{sec:diagnostics}. The prescription interpolates between the strongly magnetized funnel, where  $\beta\ll1$ and $T_i/T_e\to R_\mathrm{low}$, and the weakly magnetized disk body, where $\beta\gg1$ and $T_i/T_e\to R_\mathrm{high}$. We fix $R_\mathrm{low}=1$ and sample different values of $R_\mathrm{high}$, spanning ion- to electron-dominated heating of the disk. 

 Because a GRMHD simulation is scale-free in density, ray-tracing requires one density normalization, conventionally the mass unit $M_\mathrm{unit}$. The EHT fixes this normalization by requiring each model to reproduce M87*'s 230\,GHz compact flux density \citep{2021ApJ...910L..13E}. We cannot do the same since the Eddington ratio is one of the axes we sweep. Fixing the flux would simply collapse that axis. We therefore normalize by target accretion rate. For each simulation snapshot, \texttt{ipole} computes the accretion rate implied by the density normalization stored in the simulation output. The mass unit $M_\mathrm{unit}$ is then rescaled linearly to match a requested Eddington ratio $\fEdd \equiv\dot M/\dot M_\mathrm{Edd}$, where $\dot M_\mathrm{Edd}=L_\mathrm{Edd}/(\eta c^2)$, $L_\mathrm{Edd}=4\pi
GM_\mathrm{BH}m_pc/\sigma_\mathrm{T}$ and $\eta=0.1$ \citep[following][]{2021ApJ...910L..13E}.\footnote{The accretion rate that \texttt{ipole}’s KORAL reader computes for this rescaling is too large by a factor of $15.5$--$20.6$ depending on $|a_*|$ because the reader pairs the measure of the simulation grid with the Kerr--Schild radial four-velocity. We divide this factor out, after which our library agrees to $20\%$ with \citet{2025ApJ...985...41Z}, who image the same KORAL simulations. The images are unaffected, each being a correct solution of the transfer equation at its own density scale. Because the factor depends on spin, one requested setting maps to a cluster of $\fEdd$ values spanning $0.123$~dex rather than to a single value. Table~\ref{tab:grid} lists the cluster midpoints.} Total flux is therefore an output, and we use it as an observable (\S\ref{sec:ftot}).
 
 To isolate the effect of mass from a  change in angular size, we hold the ring's angular scale fixed by scaling the source distance in proportion to the mass ($D \propto M_\mathrm{BH}$), anchored to the values we adopt for M87*: $M_\mathrm{BH} = 6.2\times10^{9}\,M_\odot$ and $D = 16.9\,\mathrm{Mpc}$. This places the library at $D = 16.9\,\mathrm{Mpc}\,(M_\mathrm{BH}/6.2\times10^{9}\,M_\odot)$, from $10.9$\,kpc at the lowest mass to $16.9$\,Mpc at the highest. Because the construction fixes the ring's angular size, each mass sits at the distance at which it would be resolvable. This removes a channel that a real survey would exploit. The ring's angular size measures the gravitational radius $\theta_g = GM/(c^2D)$ for a known distance and is among the most direct mass probes available. In our library, the angular size is the same for every model, so mass enters the images only through the plasma density and Faraday depth. 
 
 We also sweep the inclination $i$, defined as the colatitude from the angular-momentum axis of the flow, which is parallel to the black hole spin for $a_*>0$ and antiparallel for $a_*<0$. An $i=163^\circ$ view therefore looks along the opposite spin-axis direction from an $i=17^\circ$ view. Images use the east-of-north EVPA convention with no camera rotation.

The resulting grid is $10{,}080$ parameter combinations (Table~\ref{tab:grid}). 
To emulate finite instrumental resolution, each image in the library is convolved with a circular Gaussian restoring beam of $20\,\mu$as FWHM on a common $160\,\mu$as, $160$-pixel grid. All observables are measured from the blurred image, as are the images displayed in Figure~\ref{fig:paramgrid}. Because the library holds the ring's angular scale fixed ($D\propto M_\mathrm{BH}$, above), a single beam size corresponds to the same physical scale for every model in the grid, so resolution does not vary along the mass axis. We adopt $20\,\mu$as because it is the resolution of the EHT at 230\,GHz and hence the resolution at which M87*'s published observables were measured (\S\ref{sec:M87validation}). It is a reasonable choice for BHEX as its finer beam is spent on correspondingly smaller sources; its demographic targets are resolved no better than M87* is today \citep[][Table~2 and Fig.~7]{2026PASP..138i4102A}.

\subsection{Analysis} \label{sec:analysis}
We use the library in two ways. The first, which occupies \S\S\ref{sec:accretionstate}--\ref{sec:epochs}, is an inference experiment. Training and test data are both library images, split by cross-validation, and the question is how well the observables determine the parameters in principle. Every score reported there is an out-of-fold score on held-out library models using the full observable vector. This bounds what the method could achieve with ideal data. The second way, in \S\ref{sec:M87validation}, is validation. The models are trained on the library but evaluated on real measurements of M87* taken from published EHT analyses. Only nine of our observables are reported for M87*, so those models are retrained on that reduced vector; their scores are not comparable to the ones above. Neither step applies an instrument model beyond the $20\,\mu$as blur of \S\ref{sec:imagegen}.

\subsubsection{Snapshots and time averaging} \label{sec:timeavg}

GRMHD accretion flows begin from an idealized initial condition, typically a rotating torus in hydrostatic equilibrium threaded by a weak seed magnetic field. The flow evolves into a statistically steady, turbulent accretion state. From each GRMHD simulation of a given accretion state and spin, we draw ten snapshots, evenly spaced in physical time across the quasi-steady window that follows: $t = 25{,}000$--$100{,}000\,GM/c^3$ for the MAD runs (spacing $\Delta t \approx 8350\,GM/c^3$) and $t = 5000$--$30{,}000\,GM/c^3$ for the SANE runs ($\Delta t \approx 2780\,GM/c^3$). The time separations chosen exceed the turbulence correlation time of order hundreds of $GM/c^3$, so the ten snapshots are effectively statistically independent realizations of the turbulent flow.\footnote{The gravitational time $GM/c^3$ sets the physical meaning of this cadence, and it scales linearly with mass: an interval of $1000\,GM/c^3$
corresponds to roughly six hours for a Sgr A*-mass black hole ($\sim4\times10^{6}\,M_\odot$) but nearly a full year for an M87*-mass black hole ($\sim6\times10^{9}\,M_\odot$). This mass range roughly brackets the demographic survey of BHEX. Section~\ref{sec:epochs} converts the epoch counts we report into observing cadences on this basis.} Time-averaging over them approximates the quasi-stationary state of the source rather than any single fluctuation.

During the time-averaging process, scalar quantities such as polarization fractions, flux, and ring geometry are averaged arithmetically. For the complex polarimetric and intensity modes, we record two averages of the amplitude, in the sense of coherent and incoherent averaging of signals. The incoherent average $\langle|\beta|\rangle$ is the mean of the per-snapshot amplitudes, and the coherent average $|\langle\beta\rangle|$ is the amplitude of the mean complex mode. The coherent average is reduced whenever the mode's phase varies between snapshots, so $|\langle\beta\rangle|\leq\langle|\beta|\rangle$ and their ratio measures how stable the mode's orientation is over time. The two coincide for a single snapshot. That ratio is $0.42$ for $\beta_0$ and $0.65$ for $\beta_1$ across the library, and $0.93$ for $\beta_2$, rising to $0.96$ for MADs and falling to $0.62$ for SANEs. A substantial part of the low-order polarization is therefore a transient response to turbulence.

Averaging the images themselves (rather than the observables measured from them) is close to the coherent convention: a mode whose orientation changes between epochs partly cancels in the sum, so the averaged image is less polarized than the snapshots that went into it. We retain both conventions for every mode. The two carry different information, their ratio being the coherence fraction above, and they correspond to different observing strategies. A campaign on a source with a months-to-years correlation time cannot combine its epochs into one image because the source is not the same from one to the next, so it measures each epoch separately;  the incoherent average is what it forms most directly.\footnote{$m_\mathrm{net}$ is the incoherent average $\langle|\beta_0|\rangle$, while the coherent $|\langle\beta_0\rangle|$ is a factor of $\approx2.5$ smaller in the median.}

Phases $\angle\langle\beta\rangle$ are circular means of the per-snapshot phases. Throughout, ``coherent'' and ``incoherent'' refer to this averaging. We describe the spatial order of the EVPA pattern itself, which $|\beta_2|$ measures, as its rotational symmetry \citep{2020ApJ...894..156P}.

\subsubsection{Observable vector} \label{sec:obsvector2}

The observable vector (Appendix~\ref{app:obsvector}) comprises the polarimetric $\beta$ modes up to $m=2$, the net and resolved linear- and circular-polarization fractions, the total flux, and the total-intensity ring morphology (radius, width, ellipticity, floor, and the $m=1,2$ intensity modes). We exclude the ring centroid offset (an absolute sky position) and \texttt{divmin} (a selection criterion, not a source observable). 

Several observables are phases measured on the sky, east of north. Every image in our library has the same orientation, with the projected spin axis pointing toward the bottom of the frame. Within the library, these phases are thus effectively measured relative to the spin axis. Comparing a real source with the library would require rotating the source image into a consistent frame. However, the sky orientation of a source's spin axis is generally unavailable for a generic BHEX target.
Under a rotation of the image by $\theta$, the intensity modes transform as $I_{bm}\to I_{bm}e^{-im\theta}$, while the polarimetric modes transform as $\beta_m\to\beta_m e^{-i(m-2)\theta}$. Each $\beta_m$ rotates like the intensity mode $m-2$. The only rotation-invariant polarization phase is $\angle\beta_2$, the counterpart of the intensity monopole. Following \citet{2023MNRAS.520.4867Q}, we replace $\angle\langle\beta_0\rangle$ by the invariant combination $\angle\langle\beta_0\rangle-2\angle\langle\beta_1\rangle$, and treat the intensity modes analogously with $\angle I_{b2}-2\angle I_{b1}$.  We omit $\angle\langle\beta_1\rangle$, $\angle I_{b1}$, and the ring position angle (i.e., the orientation of the fitted ellipse), which have no rotation-invariant meaning on their own. When the direction of the projected spin axis is known, the raw phases can be used; \S\ref{sec:spin} quantifies the gain (Table~\ref{tab:orient}). Magnitudes, polarization fractions, flux, and ring size and shape are unaffected by rotation. 

Separately, we record for each model two scalar measures of the emitting plasma: the optical depth and the Faraday rotation depth. Unlike the observables, which are averaged over ten snapshots, each is computed from a single snapshot by averaging the per-pixel depth returned by the radiative transfer over the image with each pixel weighted by its brightness.\footnote{Summarizing the image differently---for example, by weighting pixels by polarized rather than total brightness, or taking a median or geometric mean---moves at most 7\% of models across the Faraday-thin/thick threshold of \S\ref{sec:regimemap}. For the nine models in our sample for which we retain images at all ten snapshots, turbulent fluctuations in the density and field change the Faraday depth by a factor of only $\approx1.3$--1.6 over time, enough to move only the $\sim$10\% of models that lie that close to the Faraday-thin/thick threshold. It is worth noting that these nine models may be a small and unrepresentative sample.} Also, the optical and Faraday depths are physical diagnostics of the flow rather than image observables an instrument would measure, so they are not part of the observable vector. We use them only to define the physical regimes of \S\ref{sec:regimemap}.

\subsubsection{Models, metrics, and cross-validation} \label{sec:cv}
We recover each physical parameter from this observable vector using gradient-boosted decision trees (GBDT), an ensemble that builds an additive sequence of shallow decision trees, each fit to correct the residual errors of its predecessors \citep{2001AnSta..2903451F}. GBDT is implemented in the \texttt{HistGradientBoosting} estimators of \texttt{scikit-learn}
\citep{2011JMLR...12.2825P}. For the accretion state, a discrete label, we train a classifier and score it by the area under the receiver operating characteristic curve (ROC AUC), which is the probability that a randomly chosen MAD is assigned a higher MAD score than a randomly chosen SANE. AUC=1.0 indicates perfect separation, while AUC=0.5 is random chance.  For continuous parameters (spin, Eddington ratio, temperature, mass, and inclination), we train a regressor that predicts a real-valued number. We then score it by the coefficient of determination $R^2$, which is the fraction of the target's variance captured by the prediction. A score of $R^2=1$ is exact, $R^2=0$ matches a trivial model that predicts the mean, and negative values are worse still. 

We estimate out-of-sample performance with random $k$-fold cross-validation using \texttt{scikit-learn} (stratified for the classifier and standard for the regressor), reporting pooled out-of-fold predictions. In this approach, the data are partitioned into $k=5$ folds, each serving once as the test set while the model trains on the other $k-1$.  The grid is built to be interpolated within its spanned ranges, so random $k$-fold measures the operational skill of a model trained on the full grid and applied to sources within its spanned ranges. 

All images from one GRMHD run share the same ten turbulent snapshots, so we also score every target under a grouped split in which each of the 18 GRMHD runs (accretion state $\times$ spin) is held out in turn, removing a source's own turbulent realization from training. Recovery of the accretion state survives essentially intact, that of the Eddington ratio falls modestly, and  that of inclination falls sharply. The spin comparison is confounded by the structure of the grid since each spin appears in only one run per state. Appendix~\ref{app:grouped} reports the recovery scores and the confound.

Four splits appear in this paper. Random 5-fold over parameter combinations is the fiducial scheme and carries \S\S\ref{sec:accretionstate}--\ref{sec:regimemap}, \S\ref{sec:CP} and Appendix~\ref{app:invariants}. Leave-one-simulation-out is the grouped check just described above. Leave-one-inclination-out is used in \S\ref{sec:inclination}. Lastly, a model-level 5-fold on $n$-epoch averages is used in \S\ref{sec:epochs}.

\subsubsection{Selection cuts} \label{sec:cuts}
Two selection cuts are applied. First, a detectability cut on total flux, $F_\mathrm{tot}\ge1$\,mJy, is applied globally. It is a conservative floor below which a model would be too faint to detect and image with a realistic horizon-scale instrument. Because the library places each mass at its own distance (\S\ref{sec:imagegen}), this is a floor internal to the library (rather than a statement about population detectability), and it is not uniform across the grid: $88\%$ of models pass at $4\times10^{6}\,M_\odot$ against $46\%$ at $6.2\times10^{9}\,M_\odot$. Second, for the analyses that use observables derived from the ring intensity fits, a fit-quality cut retains only images that the $m$-ring template actually describes well. We quantify fit quality by \texttt{divmin}, which is the minimized value of the normalized cross-correlation divergence returned by the \texttt{VIDA.jl} fit \citep{2022ApJ...925..122T}. For an image $I$ and its best-fit template $\hat{I}$ over $N$ pixels, 
\begin{equation}
    \texttt{divmin} = -\log\left|\,\frac{1}{(N-1)\,\sigma_I\,\sigma_{\hat{I}}}
    \sum_{i=1}^{N}(I_i-\mu_I)(\hat{I}_i-\mu_{\hat{I}})\,\right|,
\end{equation}
where $\mu$ and $\sigma$ are the mean and standard deviation of the pixel values. The quantity inside the absolute value is the Pearson cross-correlation coefficient between image and template, so  $\texttt{divmin}\to0$ for a perfect match and grows as the fit degrades. We require $\texttt{divmin}\le0.02$ so that the ring radius, width, and asymmetry we use as observables are drawn only from images well represented by a ring. At 230\,GHz, these cuts leave 6587 (flux only) and 5384 (flux+\texttt{divmin}) time-averaged parameter combinations. This cut is not random with respect to the physics: it preferentially removes optically and Faraday thick models (\S\ref{sec:optthick}).

\subsubsection{Emulating an $n$-epoch campaign} \label{sec:nepoch}
Finally, the analysis above trains and scores on the full ten-snapshot time average. However, a real horizon-scale campaign samples the turbulent flow at only a handful of epochs. To quantify how recovery behaves in that limit, we emulate an $n$-epoch campaign and repeat the analysis for each $n=1,\dots,10$.

An $n$-epoch measurement of a model is the average of its observables over $n$ of its ten snapshots, formed in a similar manner to the ten-snapshot average described above. Because the snapshots can be treated as mutually independent, such an average stands in for $n$ independent observing epochs, and there are $\binom{10}{n}$ ways to choose which $n$ were observed.

At each $n$, we train and test on $n$-epoch averages of the same $n$, so that the library is always matched to the campaign it would be applied to. Cross-validation is performed over models; the parameter combinations are split into five folds, each serving once as the test set, so no held-out model contributes to training in any form. Every training model supplies one $n$-epoch average, which keeps the training set the same size at every $n$. This also lets the resulting curves vary with the number of epochs instead of the amount of training data. Every test model is scored on ten different choices of its $n$ snapshots, and the whole procedure is repeated for five independent choices of the training snapshots, with the scores averaged. As in \S\ref{sec:spin}, each test source is first classified and then passed to the corresponding spin regressor. Section~\ref{sec:epochs} also reports two variants: one in which the model is trained once on ten-snapshot averages and applied to $n$-epoch data, and one in which each training model supplies ten $n$-epoch averages rather than one.

\section{Results} \label{sec:results}

\begin{figure*}[htbp]
  \centering
  \includegraphics[width=\textwidth]{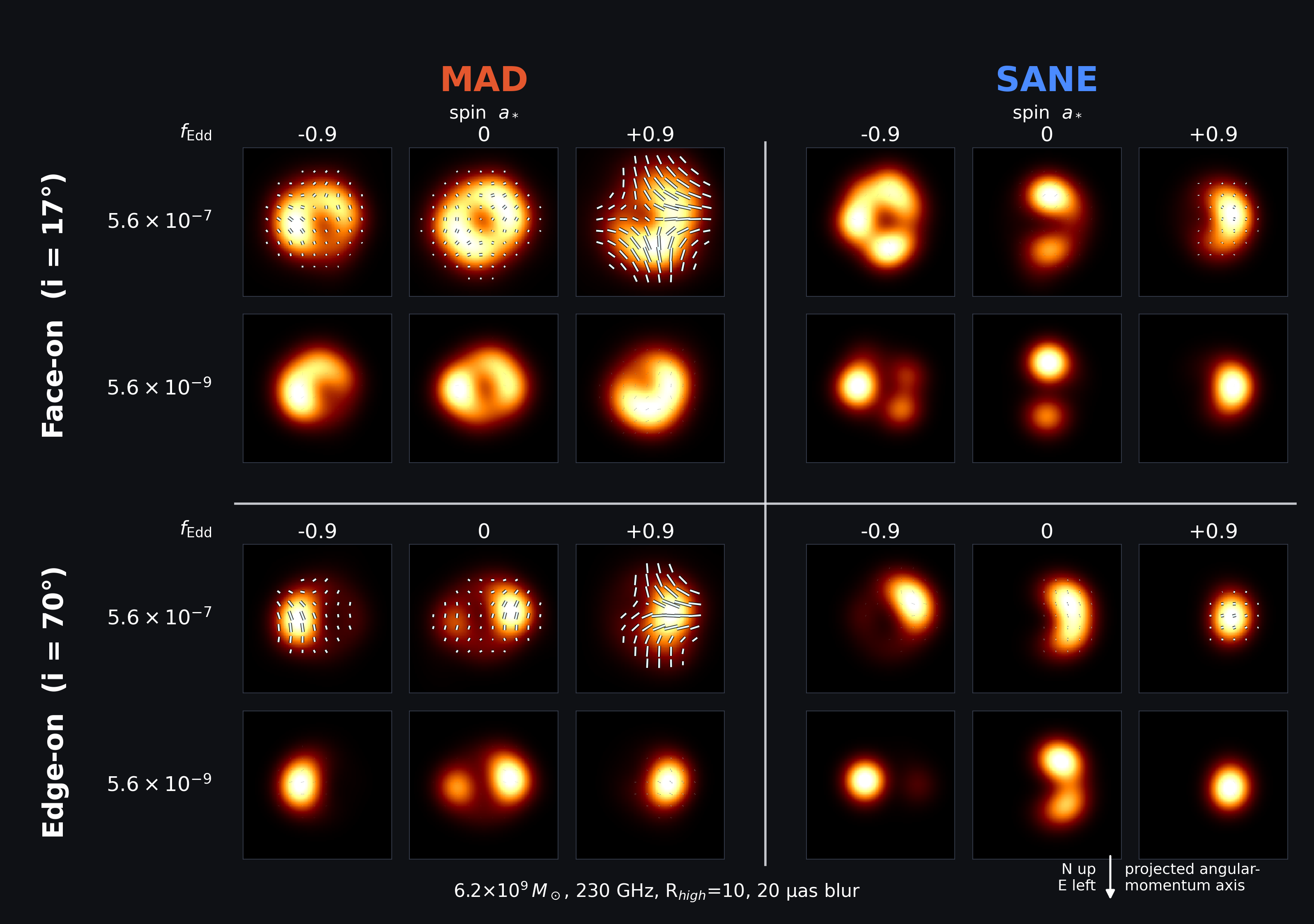}
  \caption{Representative Stokes-$I$ images across the library at fixed M87* mass ($6.2\times10^{9}\,M_\odot$), 230\,GHz, and $R_\mathrm{high}=10$, shown at the $20\,\mu$as analysis resolution (\S\ref{sec:imagegen}), with linear-polarization ticks overlaid. A vertical divider separates MAD (left) from SANE (right), and a horizontal divider separates face-on ($i=17^\circ$, top) from edge-on ($i=70^\circ$, bottom). Within each quadrant, rows vary $\fEdd$, and columns vary spin. Tick length scales as the square root of the polarized intensity, normalized to a single global peak across all panels. The key at lower right gives the sky frame and the projected angular-momentum axis of the flow, which points toward the bottom of every panel.}
  \label{fig:paramgrid}
\end{figure*}

We first note qualitatively how the images vary across the library (Figure~\ref{fig:paramgrid}). MAD sources present bright rings with ordered polarization. Meanwhile, SANEs are fainter and more turbulent. Edge-on viewing produces one-sided, Doppler-boosted crescents, while increasing spin and accretion rate brighten and thicken the emission. 

\subsection{Accretion state} \label{sec:accretionstate} 

\begin{figure*}[htbp]
  \centering
  \includegraphics[width=\textwidth]{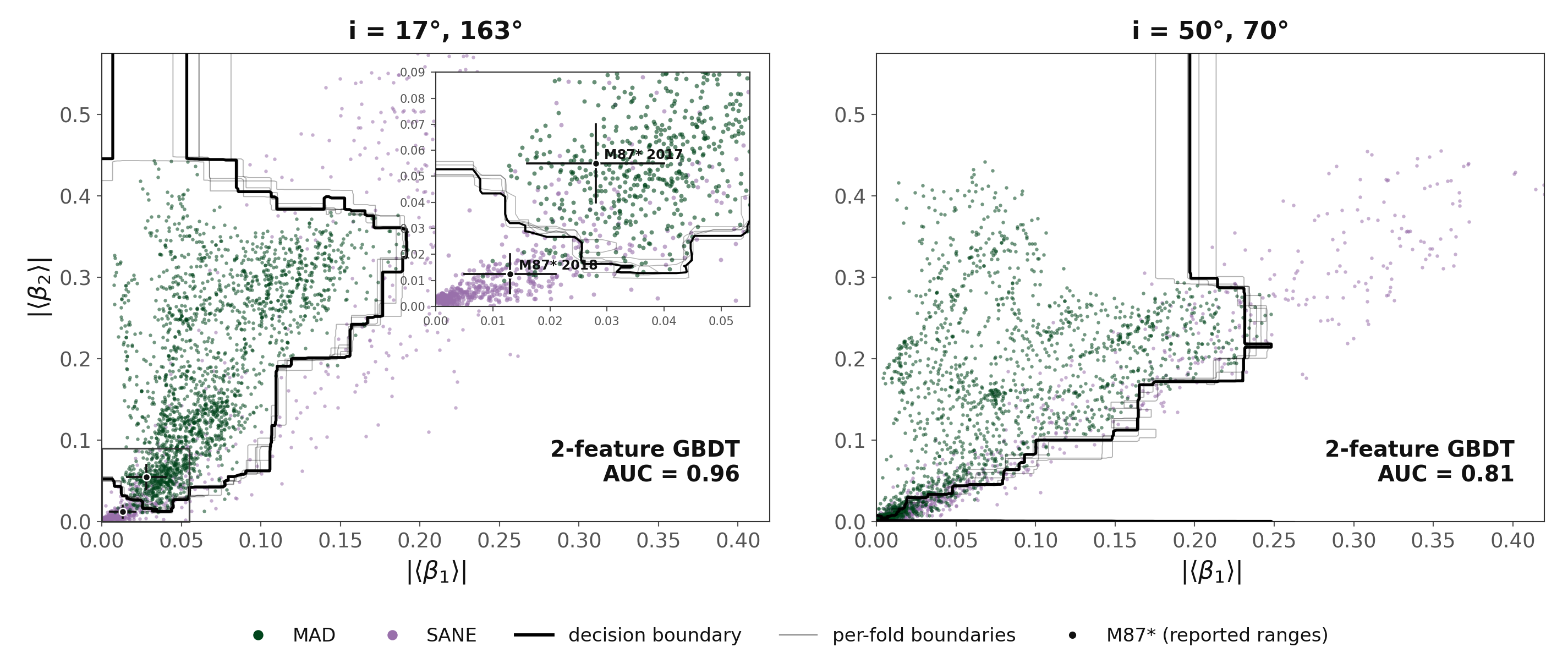}
  \caption{Two-feature decision boundary in the $(|\langle\beta_1\rangle|,|\langle\beta_2\rangle|)$ plane using a gradient-boosted classifier trained on only these two amplitudes. The heavy black curve is the decision boundary of a fit to all the data, and the five thin curves are the boundaries of the five cross-validation folds, for face-on (left) and edge-on (right) sources. The display model is regularized (\texttt{max\_iter}$=60$, \texttt{learning\_rate}$=0.12$, \texttt{max\_leaf\_nodes}$=6$, and \texttt{min\_samples\_leaf}$=40$, so that no cut isolates fewer than 40 models), and the quoted AUC is out-of-fold. The cut separates the states face-on (AUC $=0.96$) but fragments edge-on, where the classes overlap (AUC $=0.81$). M87*'s 2017 and 2018 measurements (black, the reported ranges) are overlaid on the face-on panel ($i=163^\circ$). The inset magnifies the low-polarization corner they occupy at the bottom edge of the MAD locus.}
  \label{fig:boundary}
\end{figure*}

\begin{figure*}[htbp]
  \centering
  \includegraphics[width=\textwidth]{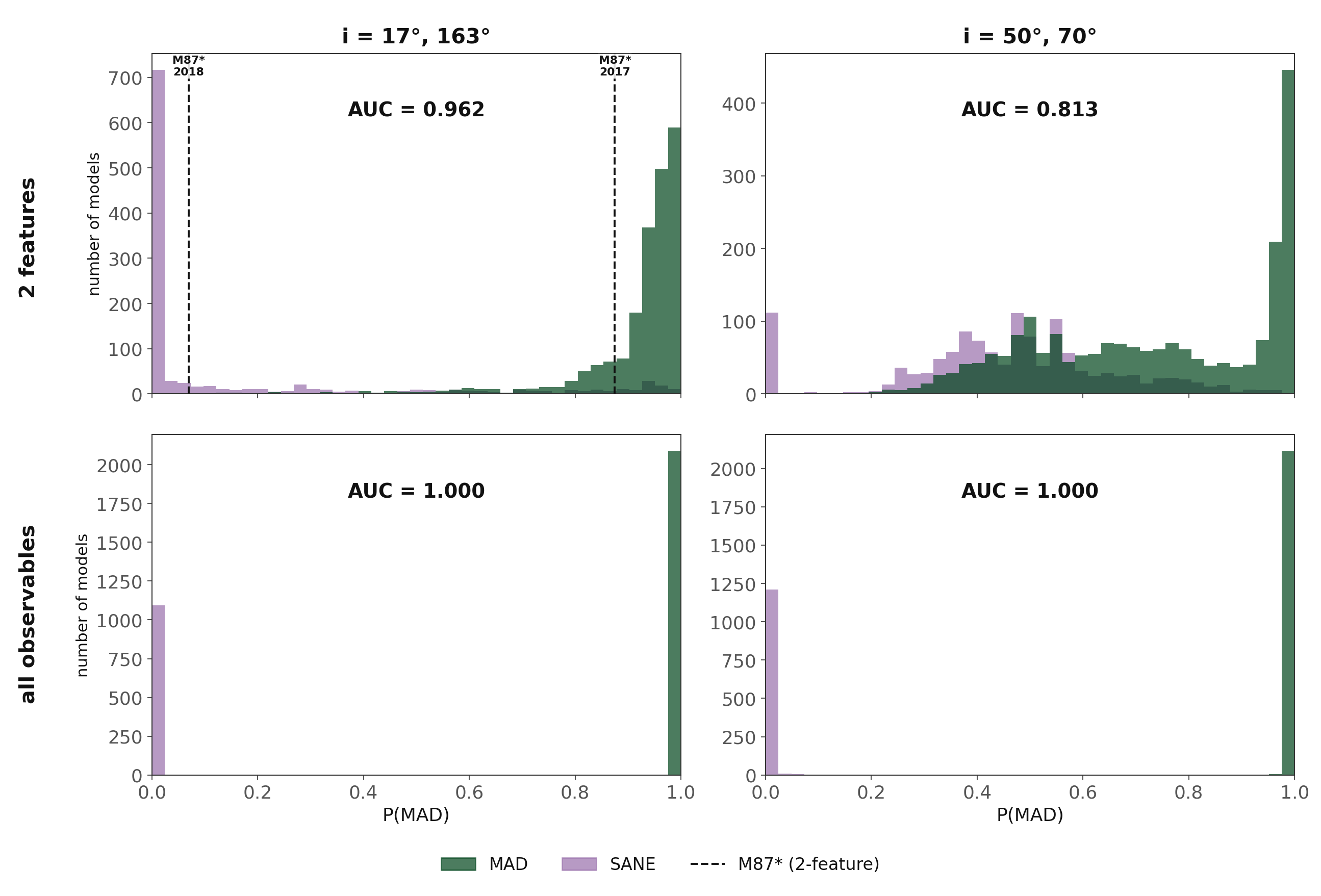}
  \caption{Out-of-sample $P(\mathrm{MAD})$ distributions for a two-feature classifier (top row) and the full observable vector (bottom row), at face-on (left) and edge-on (right) inclinations. Two features degrade with inclination (AUC $0.96\to0.81$); the full model separates the states near-perfectly at both inclinations (AUC $=1.000$). Dashed lines mark both of M87*'s epochs under the two-feature model (2017: $0.88$; 2018: $0.07$). M87* lacks most of the full observable vector and cannot be placed on the bottom row.}
  \label{fig:pmad}
\end{figure*}

In the plane of the dipole and quadrupole amplitudes, $|\langle\beta_1\rangle|$ and $|\langle\beta_2\rangle|$, a gradient-boosted classifier restricted to those two features finds a clean decision boundary that walls off MADs from SANEs for face-on sources (AUC $=0.96$; Figure~\ref{fig:boundary}). However, for edge-on sources, the same two observables overlap, and the boundary fragments without cleanly separating the classes (AUC $=0.81$). This inclination dependence and its remedy are quantified by the out-of-sample predicted-probability distributions (Figure~\ref{fig:pmad}). With two features, the predicted $P(\mathrm{MAD})$ is cleanly bimodal face-on but smears into overlap edge-on (AUC $0.96 \to 0.81$). Meanwhile, the full observable vector---all polarimetric modes plus the ring-morphology features---restores near-perfect, inclination-independent separation. The predicted $P(\mathrm{MAD})$ collapses to sharp peaks at 0 for SANEs and 1 for MADs at both inclinations (AUC $=1.000$ for face-on and edge-on). The additional observables separate the states along directions that a two-observable projection cannot access.

\subsection{Spin} \label{sec:spin}

\begin{figure*}[htbp]
  \centering
  \includegraphics[width=\textwidth]{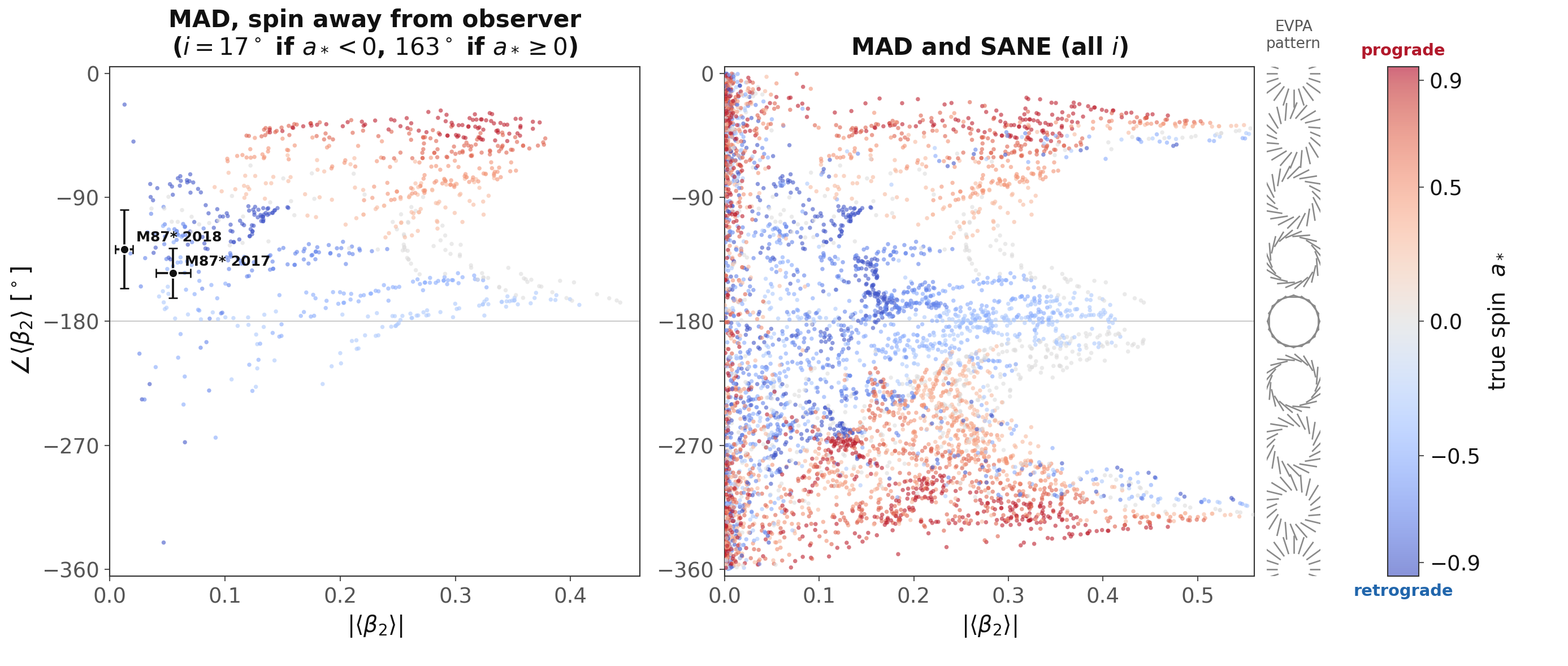}
  \caption{The two $\beta_2$ diagnostics: the quadrupole phase $\angle\langle\beta_2\rangle$ against the coherent magnitude $|\langle\beta_2\rangle|$, colored by true spin $a_*$. Left: face-on MADs viewed with the black hole spin pointing away from the observer, as for M87* ($i=17^\circ$ for $a_*<0$, $163^\circ$ for $a_*\geq0$), so each spin appears once. The spins settle into ordered bands. M87*'s two epochs (black, the reported ranges) fall among retrograde models. Right: adding all inclinations and the SANEs smears the bands, with SANEs collapsing toward $|\langle\beta_2\rangle|\approx0$. The key shows the EVPA pattern of a pure $\beta_2$ mode at each phase: radial at $0^\circ$, azimuthal at $-180^\circ$, and spirals of opposite handedness in between. All spin figures use $[-360^\circ,0^\circ)$. Figure~\ref{fig:scatterstate} uses $[-180^\circ,180^\circ)$ because the SANEs cluster near $0^\circ$.}
  \label{fig:spinbyeye}
\end{figure*}

Another science goal is inferring spin and understanding how it is recovered depending on the accretion state classified by the above model. Figure~\ref{fig:spinbyeye} plots the two established $\beta_2$ diagnostics against each other: the quadrupole phase $\angle\langle\beta_2\rangle$, which tracks spin through frame dragging \citep{2026ApJ...997..113W}, and its amplitude $|\langle\beta_2\rangle|$, the state diagnostic of \citet{2020ApJ...894..156P}, colored by true spin. Both are independent of how the source is oriented on the sky (\S\ref{sec:obsvector2}). As with the state classifier above, this pair is the interpretable baseline against which we test the full observable vector. For face-on MADs viewed with the black hole spin pointing away from the observer, as for M87* (left panel; $i=17^\circ$ for retrograde and $163^\circ$ for prograde models, following \citealt{2021ApJ...910L..13E}), the spins stratify into ordered bands. The phase runs from $\approx-40^\circ$ at $a_*=0.9$ through $\approx-125^\circ$ at $a_*=0$ to $\approx-175^\circ$ at $a_*=-0.3$, then turns back toward $\approx-100^\circ$ for the most retrograde spins. Hence, the phase is two-valued (spin $R^2=0.60$). $i=17^\circ$ and $i=163^\circ$ yield mirror-reflected phase patterns, so holding the spin pointing away splices a retrograde branch measured at $i=17^\circ$ onto a prograde branch measured at $i=163^\circ$. Within either inclination alone, the phase runs monotonically over $\sim$215$^\circ$ (Figure~\ref{fig:scattermad}). The amplitude, lowest for strongly retrograde flows, breaks this degeneracy, and the pair recovers spin at $R^2=0.91$ in this view ($0.90$ pooling both face-on inclinations;
Table~\ref{tab:orient}).  Adding every other inclination and the SANEs (right panel) dissolves the ordered bands: SANEs collapse toward $|\langle\beta_2\rangle|\approx0$, where the phase is poorly defined and all spins mix.

M87*'s measured $|\beta_2|$ and $\angle\beta_2$ are overlaid on the face-on panel of Figure~\ref{fig:spinbyeye}. Both epochs fall among retrograde models in the sparsely populated low-$|\beta_2|$ corner occupied by the most strongly retrograde flows. This placement assumes the measured phase is intrinsic to the source. A uniform Faraday screen between M87* and Earth would displace $\angle\beta_2$ by twice the angle it rotates the EVPA, leaving all amplitudes unchanged (\S\ref{sec:limitation}). The sign of the inferred spin is robust to a screen of the size M87*'s observed rotation measure implies, but its magnitude may not be.\footnote{M87*'s observed rotation measure is of order $10^{5}\,\mathrm{rad\,m^{-2}}$ \citep{2021ApJ...910L..14G}; if a screen of that magnitude were entirely external to the flow, it would shift $\angle\beta_2$ by $\approx20^\circ$ at $230$\,GHz, against the $\sim$116$^\circ$ spanned by the MAD distribution at M87*'s mass and viewing geometry (\S\ref{sec:M87validation}).} The overlay is consistent with the retrograde spin recovered in \S\ref{sec:M87validation}, though this placement is only for illustration and is not how M87*'s spin is inferred later.

\begin{figure*}[htbp]
  \centering
  \includegraphics[width=\textwidth]{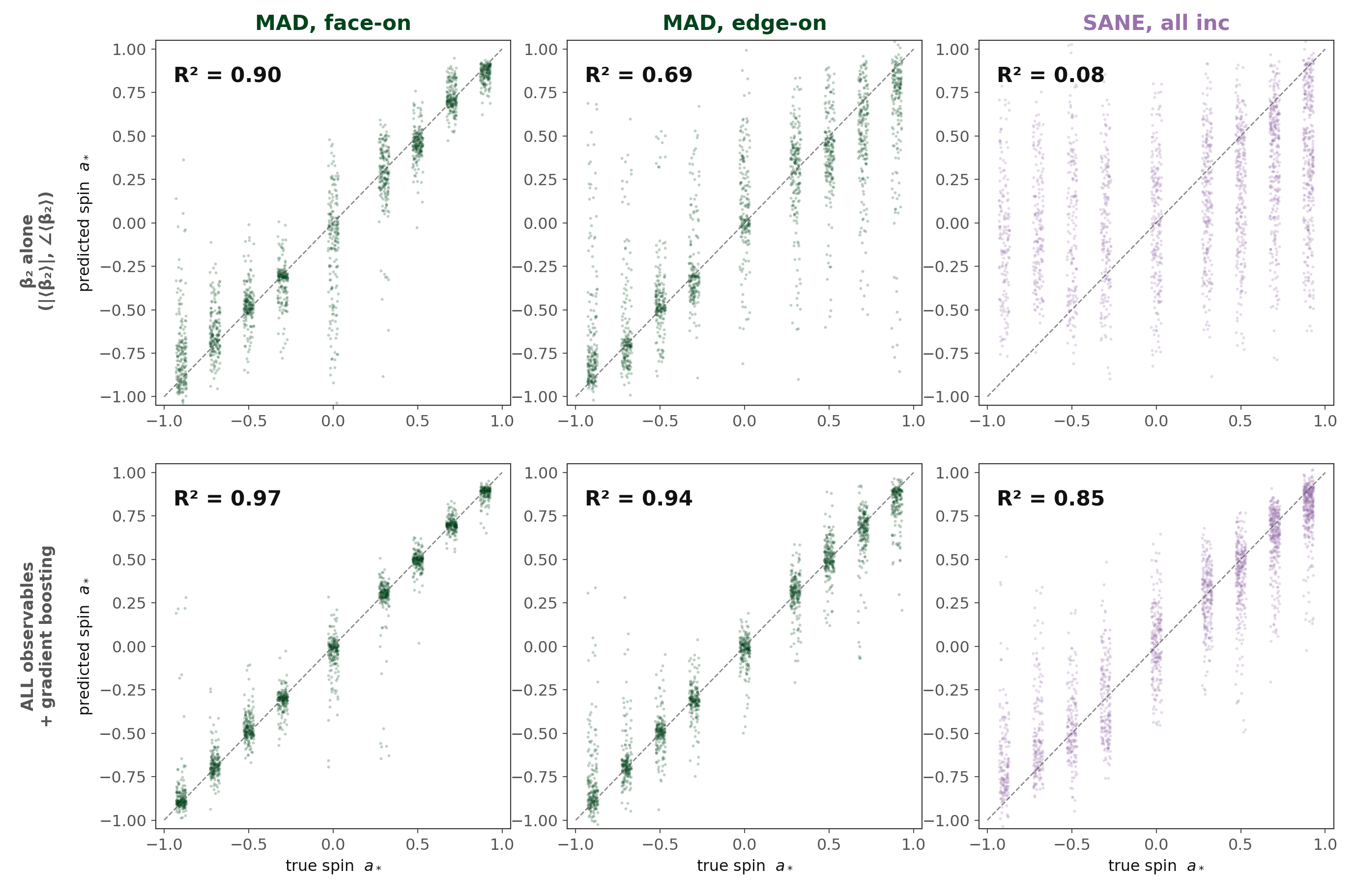}
  \caption{Out-of-sample predicted vs.\ true spin (random 5-fold CV), for models fit within a single regime. Top row: $\beta_2$ alone ($|\langle\beta_2\rangle|$, $\angle\langle\beta_2\rangle$; Figure~\ref{fig:spinbyeye}) recovers spin well only for face-on MADs ($R^2=0.90$) with worse performance on inclined ($0.69$) or turbulent ($0.08$) sources. Bottom row: the full observable vector, fed to a gradient-boosted regressor, pulls every regime back onto the diagonal ($R^2=0.97$, $0.94$, $0.85$ for face-on MADs, edge-on MADs, and SANEs). Both rows use only orientation-free observables.}
  \label{fig:spinrec}
\end{figure*}

The consequence is made quantitative in Figure~\ref{fig:spinrec}. Restricted to $\beta_2$ alone (top row), recovery is good for face-on MADs ($R^2 = 0.90$) but worsens once the source is inclined ($0.69$) or turbulent ($0.08$). Handing the full observable vector to the gradient-boosted regressor (bottom row) pulls every regime back on the diagonal: $R^2 = 0.97$, $0.94$, and $0.85$ for face-on MADs, edge-on MADs, and SANEs, respectively. Spin is thus recoverable across the population, but only the full observable vector succeeds outside the face-on-MAD regime.

Consistently, the best single spin correlate differs by state. For MADs, it is the dipole amplitude $|\langle\beta_1\rangle|$, with an absolute value of the Pearson correlation coefficient of $|r|=0.57$. For SANEs, no single observable correlates strongly with spin; the best, the intensity-mode ratio $\langle|I_{b2}|/|I_{b1}|\rangle$, reaches only $|r|=0.32$. SANE spin appears to be multi-dimensional, recovered from the combined ring morphology and low-order polarization rather than any one mode.

Everything above uses only orientation-free quantities. If the direction of the spin axis on the sky is known, the dipole phase $\angle\langle\beta_1\rangle$ becomes usable as well over its full $360^\circ$ range. An observed jet, which most identified BHEX targets have \citep{2025ApJ...985...41Z}, fixes the axis line but not its direction. The line alone recovers nothing beyond $\beta_2$ ($R^2=0.69$). Table~\ref{tab:orient} shows what it provides. Measured in the frame where the spin axis points toward the bottom of the image and paired with $\angle\langle\beta_2\rangle$, using $\angle\langle\beta_1\rangle$ helps recover face-on MAD spin at $R^2=0.93$, slightly better than $\beta_2$ alone. In addition, it carries a sign rule: among face-on MADs, no prograde source produces a negative time-averaged dipole phase (0 of 367 at $i=17^\circ$ and 0 of 360 at $i=163^\circ$). A negative $\angle\langle\beta_1\rangle$ appears to be a sufficient but not necessary signature of retrograde spin. The full observable vector barely depends on the orientation ($R^2=0.89$ versus $0.90$), and neither does the inclination under this split ($0.76$ versus $0.85$; Table~\ref{tab:orient}).\footnote{The orientation matters more for inclination under the leave-one-inclination-out split of \S\ref{sec:inclination}, where its $R^2$ falls from $-1.17$ to $-1.55$ when the orientation is withheld. Both values are far below zero because no held-out inclination can be interpolated from the remaining three; the gap between them is likely because the position of the Doppler crescent relative to the spin axis encodes the viewing geometry.}

\begin{table*}[t]
\centering
\caption{Recovery under three assumptions about the sky orientation of the projected spin axis (random 5-fold CV, flux+\texttt{divmin}, 230\,GHz). \emph{Known}: phases measured in the library frame (e.g., from a resolved, sense-determined jet). \emph{Axis only}: the axis line is known but not its sense, so odd-$m$ phases are folded modulo $180^\circ$. \emph{Unknown}: rotation-invariant quantities only, the fiducial analysis (\S\ref{sec:obsvector2}).}
\label{tab:orient}
\begin{tabular}{llccc}
\toprule
 & & known & axis only & unknown \\
\midrule
\multirow{3}{*}{$\beta_2$ alone} & spin, MAD face-on ($R^2$) & 0.90 & 0.90 & 0.90 \\
 & spin, MAD edge-on & 0.69 & 0.69 & 0.69 \\
 & spin, SANE & 0.08 & 0.08 & 0.08 \\
\midrule
\multirow{3}{*}{two phases} & spin, MAD face-on ($R^2$) & 0.93 & 0.69 & 0.69 \\
 & spin, MAD edge-on & 0.53 & 0.48 & 0.49 \\
 & spin, SANE & $-0.04$ & $-0.05$ & $-0.06$ \\
\midrule
\multirow{6}{*}{full vector} & state (AUC) & 1.000 & 1.000 & 1.000 \\
 & spin, pooled ($R^2$) & 0.90 & 0.89 & 0.89 \\
 & spin, MAD face-on & 0.98 & 0.97 & 0.97 \\
 & spin, MAD edge-on & 0.94 & 0.94 & 0.94 \\
 & spin, SANE & 0.86 & 0.86 & 0.85 \\
 & inclination ($R^2$) & 0.85 & 0.78 & 0.76 \\
\bottomrule
\end{tabular}
\end{table*}

\subsection{Robustness to total flux} \label{sec:ftot}

The absolute scale of the total flux is set by the density normalization and the uncertain electron model. We test how much parameter recovery leans on total flux by re-fitting and re-scoring the full-observable model with and without $F_\mathrm{tot}$ under the same random 5-fold cross-validation ($n=5384$). Table~\ref{tab:ftot} reports the resulting scores.

\begin{table}[htbp]
\centering
\caption{Recovery score when total flux ($F_\mathrm{tot}$) and/or circular polarization
(CP; $v_\mathrm{net}, v_\mathrm{avg}$) are removed from the observable vector (random 5-fold CV, orientation-free observables;
flux+\texttt{divmin} cut, 230\,GHz; $n=5384$; masses free).}
\label{tab:ftot}
\begin{tabular}{lccccc}
\toprule
target & metric & full & no $F_\mathrm{tot}$ & no CP & no $F_\mathrm{tot}$+CP \\
\midrule
state & AUC & 1.000 & 1.000 & 0.999 & 0.997 \\
spin & $R^2$ & 0.892 & 0.886 & 0.867 & 0.859 \\
incl. & $R^2$ & 0.760 & 0.752 & 0.713 & 0.719 \\
$R_\mathrm{high}$ & $R^2$ & 0.790 & 0.675 & 0.659 & 0.572 \\
$\fEdd$ & $R^2_{\log}$ & 0.869 & 0.704 & 0.839 & 0.597 \\
mass & $R^2_{\log}$ & 0.723 & 0.465 & 0.621 & 0.352 \\
\bottomrule
\end{tabular}
\end{table}

Removing the total flux leaves the state AUC at 1.000 and the spin $R^2$ at 0.886 against 0.892. They are carried by polarization structure, not by flux, and are therefore robust to  $F_\mathrm{tot}$'s expected unreliability. This is expected by construction since the $\beta$ modes are normalized by the enclosed Stokes-$I$ flux (Equation~\eqref{eq:beta}). Thus, the polarization pattern is invariant to the absolute flux scale. The total flux enters only where the physics couples to brightness, as in the accretion rate and mass. Inclination is likewise immune  to the removal of total flux ($0.760$ to $0.752$). Notably, the Eddington ratio falls from $R^2=0.87$ to $0.70$ and mass from 0.72 to 0.47.\footnote{It is tempting to discount the decrease in mass-recovery accuracy on the grounds that mass is externally known. However, this holds only for a minority of targets. M87* and Sgr A* have masses fixed to $\sim$10\% or better by resolved stellar dynamics  \citep{2011ApJ...729..119G, 2019ApJ...875L...6E} and by individual stellar orbits for Sgr A* \citep{2019Sci...365..664D,2022A&A...657L..12G}. Meanwhile, most black holes in a BHEX-era demographic sample have masses uncertain by factors of a few, inferred indirectly through scaling relations ($M$--$\sigma$) \citep{2000ApJ...539L...9F, 2000ApJ...539L..13G} or virial estimates. Horizon-scale imaging is among the most direct mass probes available: the ring's angular size measures the gravitational radius $\theta_g = GM/(c^2 D)$ for a known distance. A demographic pipeline should therefore aim to recover the mass and cross-validate it against the independent dynamical and scaling-relation methods.}

\subsection{Top features}
To see what the full observable vector leans on, we rank its contents by out-of-fold permutation importance (Table~\ref{tab:imp_grouped}). Observables within a family are strongly correlated, and permuting them one at a time divides credit among them, so we first permute whole families of observables under a single shared row permutation. Read this way, the accretion state draws on linear and circular polarization in comparable measure ($47.2\%$ and $41.3\%$), while spin separates by state: MAD spin is carried by linear polarization ($81.8\%$) and SANE spin by total-intensity morphology ($73.0\%$), independently confirming the regime map of \S\ref{sec:regimemap}.

Permuting observables one at a time (Table~\ref{tab:imp_full}) resolves which member of each family does the work. The state is separable on the rotational symmetry of the polarization alone when viewed face-on (\S\ref{sec:accretionstate}). MAD spin is dominated by the quadrupole phase $\angle\langle\beta_2\rangle$, whereas SANE spin migrates to the ring radius and the intensity-mode ratio. For the state, however, the single-feature ranking puts $v_\mathrm{avg}$ at $78\%$, far above its $41.3\%$ family share. The many correlated linear-polarization observables divide their credit among themselves, while circular polarization has only two features and does not. The state is still recovered at AUC $=0.997$ once it and the flux are removed, with the signal redistributing to the resolved linear polarization and the ring width (Table~\ref{tab:imp_full}, lower panel).

\begin{table}[t]
\centering
\caption{Grouped permutation importance. Each family of observables is permuted under a single shared row permutation, out of fold (5 folds $\times$ 3 seeds; random 5-fold CV, flux+\texttt{divmin}, 230\,GHz). The resulting drop in score is expressed as a share of the total positive importance. Linear polarization comprises the $\beta$ modes and the net and resolved linear-polarization fractions; circular polarization comprises $v_\mathrm{net}$ and $v_\mathrm{avg}$; total intensity comprises the ring morphology and the intensity modes $I_{bm}$.}
\label{tab:imp_grouped}
\begin{tabular}{lccc}
\toprule
family & accretion & spin & spin \\
 & state & (MAD) & (SANE) \\
\midrule
linear polarization   & 47.2\% & 81.8\% &  8.7\% \\
circular polarization & 41.3\% & 11.2\% &  5.6\% \\
total intensity       &  3.0\% &  6.7\% & 73.0\% \\
total flux            &  8.6\% &  0.3\% & 12.6\% \\
\bottomrule
\end{tabular}
\end{table}

\begin{table*}[t]
\centering
\caption{Most informative individual observables for recovering the accretion state and spin, ranked by out-of-fold permutation importance (share of total positive importance; averaged over 5 folds $\times$ 3 seeds; random 5-fold CV, flux+\texttt{divmin}, 230\,GHz). The feature set is the full orientation-free observable vector (\S\ref{sec:obsvector2}). Upper panel: the full vector. Lower panel: with the total flux $F_\mathrm{tot}$ and the circular polarization ($v_\mathrm{net}$, $v_\mathrm{avg}$) removed, where the state signal redistributes to the resolved linear polarization and the ring width while the state remains recoverable at AUC~$=0.997$. The spin rankings are essentially unchanged between the panels, confirming that neither the MAD nor the SANE spin channel relies on flux or circular polarization. Credit is divided among correlated observables here; Table~\ref{tab:imp_grouped} permutes whole families instead.}
\label{tab:imp_full}
\begin{tabular}{clll}
\toprule
 & accretion state & spin (MAD) & spin (SANE) \\
\midrule
\multicolumn{4}{l}{\emph{full observable vector}} \\
1 & $v_\mathrm{avg}$ (78\%)                 & $\angle\langle\beta_2\rangle$ (55\%) & ring radius (32\%) \\
2 & $F_\mathrm{tot}$ (17\%)                 & $|\langle\beta_1\rangle|$ (12\%)     & $F_\mathrm{tot}$ (13\%) \\
3 & $m_\mathrm{avg}$ (3\%)                  & $\langle|\beta_2|\rangle$ (9\%)      & $\langle |I_{b2}|/|I_{b1}| \rangle$ (13\%) \\
4 & $\angle\langle\beta_2\rangle$ (0.8\%)   & $v_\mathrm{avg}$ (7\%)               & ring ellipticity (10\%) \\
5 & $\langle|\beta_1|\rangle$ (0.5\%)       & $v_\mathrm{net}$ (3\%)               & $\langle|I_{b1}|\rangle$ (6\%) \\
\midrule
\multicolumn{4}{l}{\emph{without total flux and circular polarization}} \\
1 & $m_\mathrm{avg}$ (23\%)                 & $\angle\langle\beta_2\rangle$ (55\%) & ring radius (34\%) \\
2 & ring width (22\%)                       & $|\langle\beta_1\rangle|$ (12\%)     & ring width (16\%) \\
3 & $|\langle\beta_2\rangle|$ (13\%)        & $\langle|\beta_2|\rangle$ (8\%)      & $\langle |I_{b2}|/|I_{b1}| \rangle$ (14\%) \\
4 & $\angle\langle\beta_2\rangle$ (12\%)    & $\langle |I_{b2}|/|I_{b1}| \rangle$ (5\%) & ring ellipticity (12\%) \\
5 & $\langle|I_{b1}|\rangle$ (8\%)          & $|\langle\beta_0\rangle|$ (3\%)      & ring floor (6\%) \\
\bottomrule
\end{tabular}
\end{table*}

\subsection{Physical interpretation: a regime map} \label{sec:regimemap}

The permutation importances tell us which observables the model uses, but not where each one works or why. To turn the recovery into a physical picture rather than a black box, we ask: within a given corner of parameter space, what is the smallest interpretable set of observables that separates the states or recovers spin? For each physical regime, we search all pairs of observables with a shallow decision tree, rescore the 20 most promising pairs under out-of-fold cross-validation, and report the best. This search asks a different question from the one the importance tables answer (Tables~\ref{tab:imp_grouped} and \ref{tab:imp_full}): not which observables the full model leans on when all of them are available, but which few observables an observer should actually measure in a given regime. We therefore restrict the search to quantities that do not depend on the unknown sky orientation of the spin axis. We further exclude the total flux, whose absolute scale is set by the density normalization and the electron model (\S\ref{sec:ftot}), and the circular polarization, which is both hard to interpret and hard to measure (\S\ref{sec:CP}).\footnote{Circular polarization is not easily interpretable, being produced by three competing pathways, namely intrinsic emission, Faraday conversion mediated by Faraday rotation, and Faraday conversion mediated by a line-of-sight twist of the field \citep{2021MNRAS.505..523R}. Hence, a measured $v_\mathrm{avg}$ does not correspond to any one property of the flow. Circular polarization is also the hardest of our observables to measure: the EHT reports a detection of nonzero circular polarization in M87* but only an upper limit of $3.7\%$ on the resolved fraction \citep{2023ApJ...957L..20E}. The combined restriction on the total flux and circular polarization costs little. Against an unrestricted search they lower the best state AUC by at most $0.011$ and the best spin $R^2$ by at most $0.057$, and in 5 of 8 spin cells and 2 of 4 state cells the unrestricted best pair is already one of the robust ones.}

\begin{figure*}[htbp]
  \centering
  \begin{subfigure}{0.49\linewidth}
    \centering
    \includegraphics[width=\linewidth]{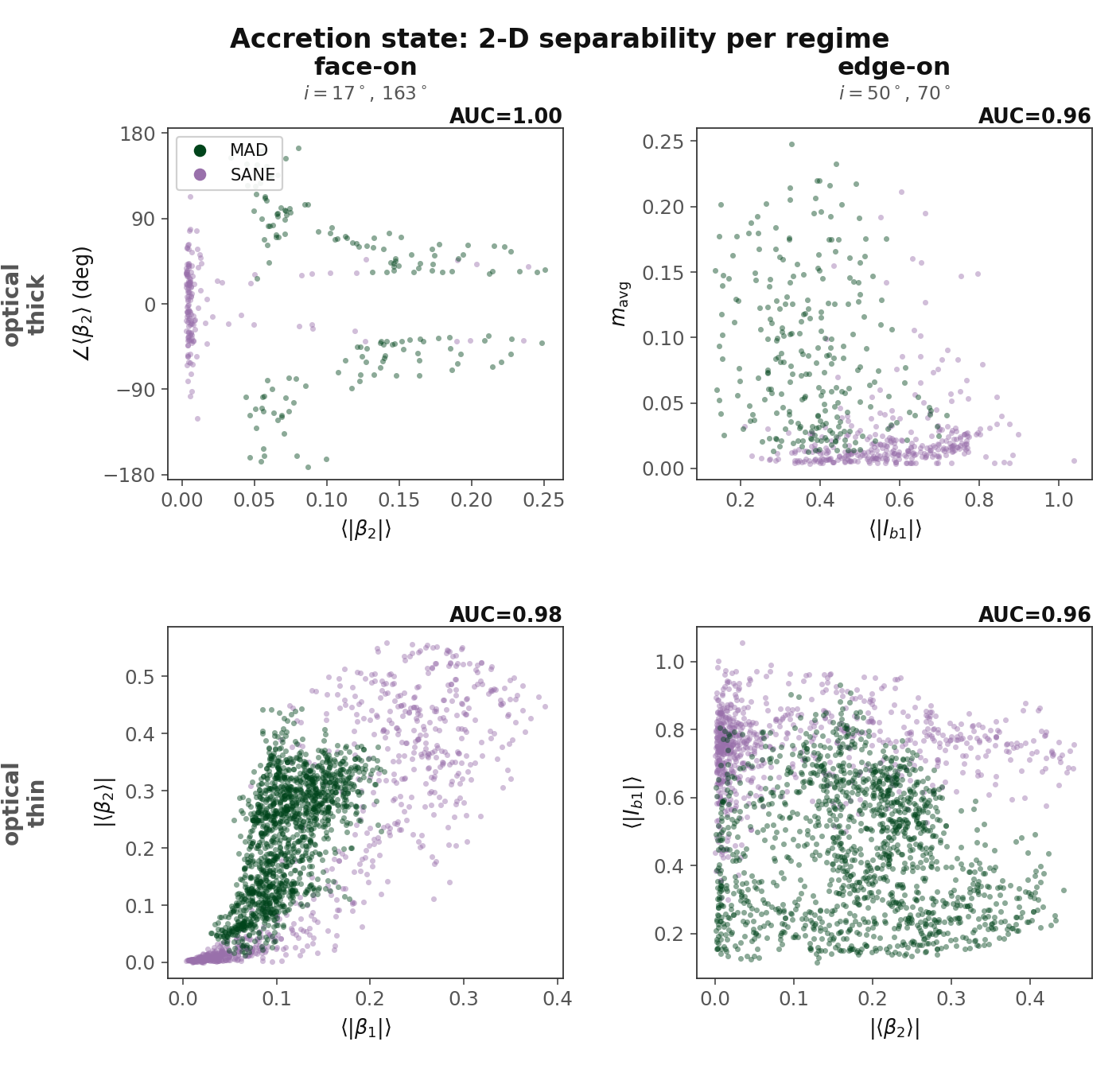}
    \caption{Accretion-state separability by regime.}
    \label{fig:scatterstate}
  \end{subfigure}
  \hfill
  \begin{subfigure}{0.49\linewidth}
    \centering
    \includegraphics[width=\linewidth]{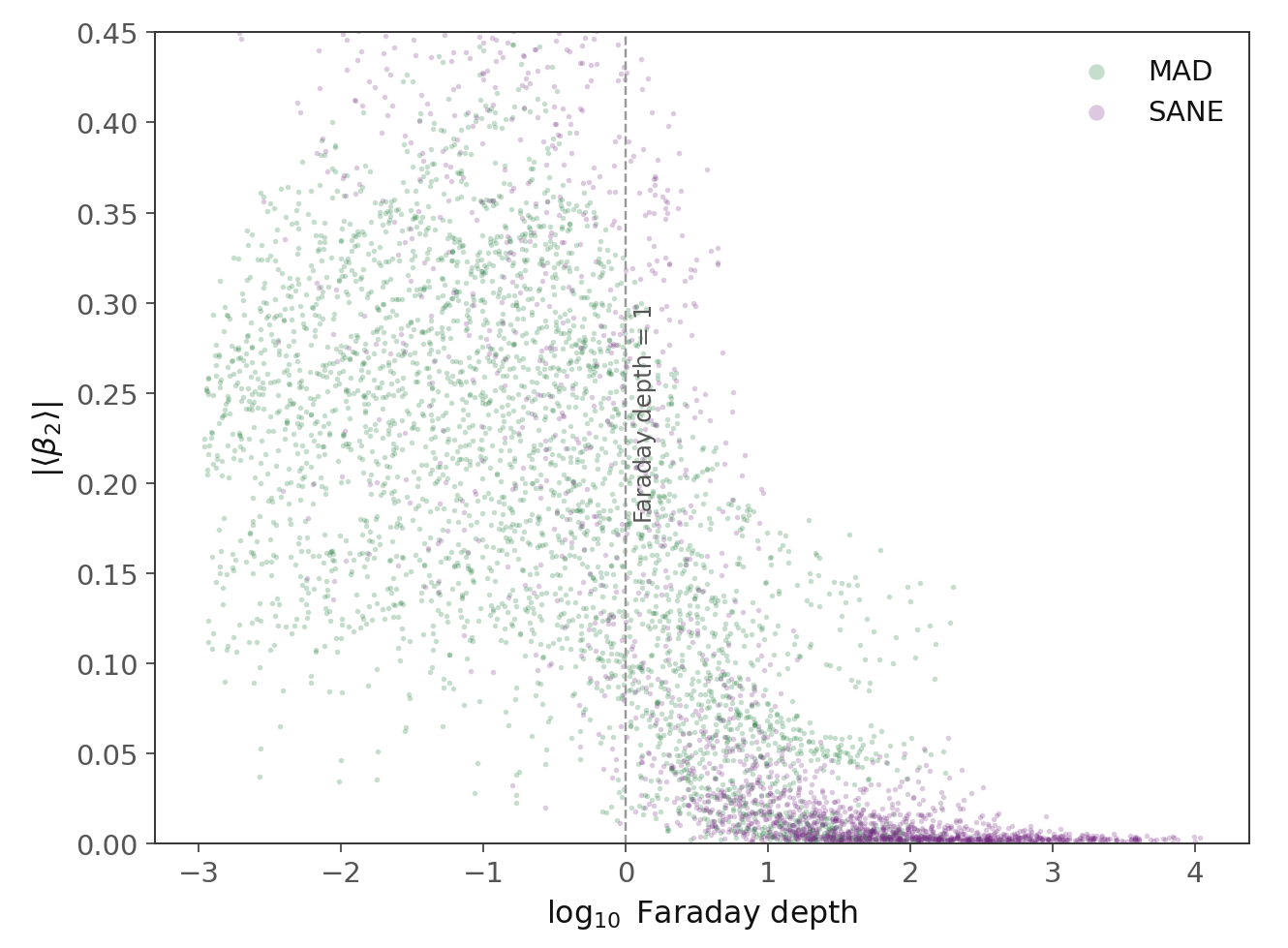}
    \caption{$|\langle\beta_2\rangle|$ vs.\ Faraday depth.}
    \label{fig:faraday}
  \end{subfigure}
  \caption{\textbf{(a)} Two-dimensional separability of the accretion state within each physical regime (inclination $\times$ optical depth). Each cell plots the best robust feature pair (MAD green, SANE purple) with its out-of-fold AUC. Rows are optically thick (top) / thin (bottom), columns face-on / edge-on. Face-on, the states split on the low-order
  polarization modes alone---the dipole and quadrupole amplitudes where the flow is optically thin, the quadrupole amplitude and its phase where it is optically thick. Edge-on, the
  crescent amplitude $\langle|I_{b1}|\rangle$ carries the separation. \textbf{(b)} Quadrupole amplitude $|\langle\beta_2\rangle|$ versus emission-weighted Faraday depth for MAD (green) and SANE (purple) models. Faraday rotation depolarizes the ordered EVPA pattern: $|\langle\beta_2\rangle|$ collapses as Faraday depth rises (Pearson $r=-0.63$ MAD, $-0.80$ SANE, against log depth). MADs are predominantly Faraday-thin and SANEs Faraday-thick (medians $0.30$ vs.\ $10.1$; $0.86$ and $11.9$ before the ring-fit cut, which preferentially removes the most Faraday-thick sources). Faraday depth determines whether the polarization
  channel for spin, $\angle\langle\beta_2\rangle$, survives.}
  \label{fig:statefaraday}
\end{figure*}

\begin{figure*}[htbp]
  \centering
  \begin{subfigure}{0.49\linewidth}
    \centering
    \includegraphics[width=\linewidth]{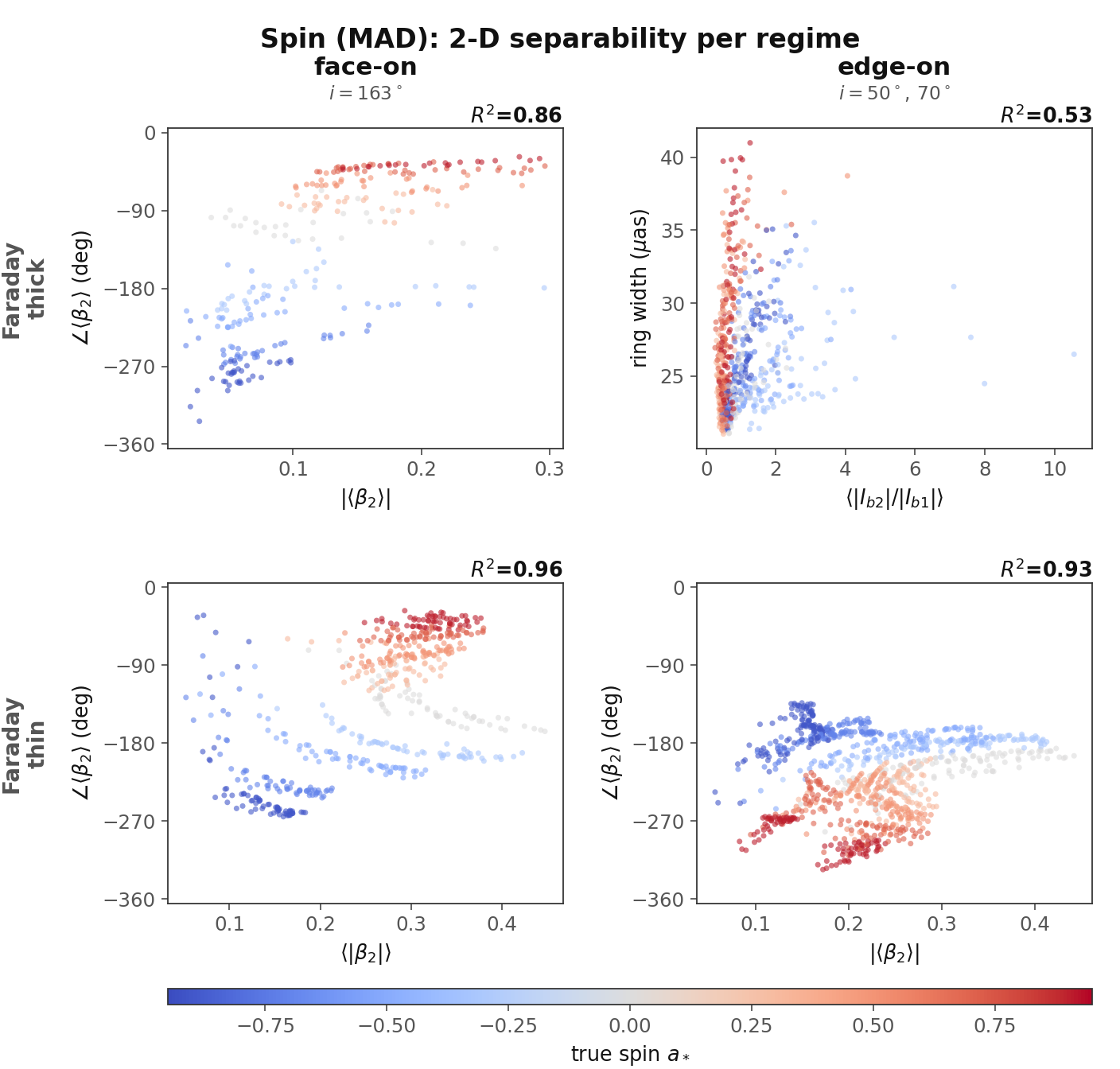}
    \caption{MAD models.}
    \label{fig:scattermad}
  \end{subfigure}
  \hfill
  \begin{subfigure}{0.49\linewidth}
    \centering
    \includegraphics[width=\linewidth]{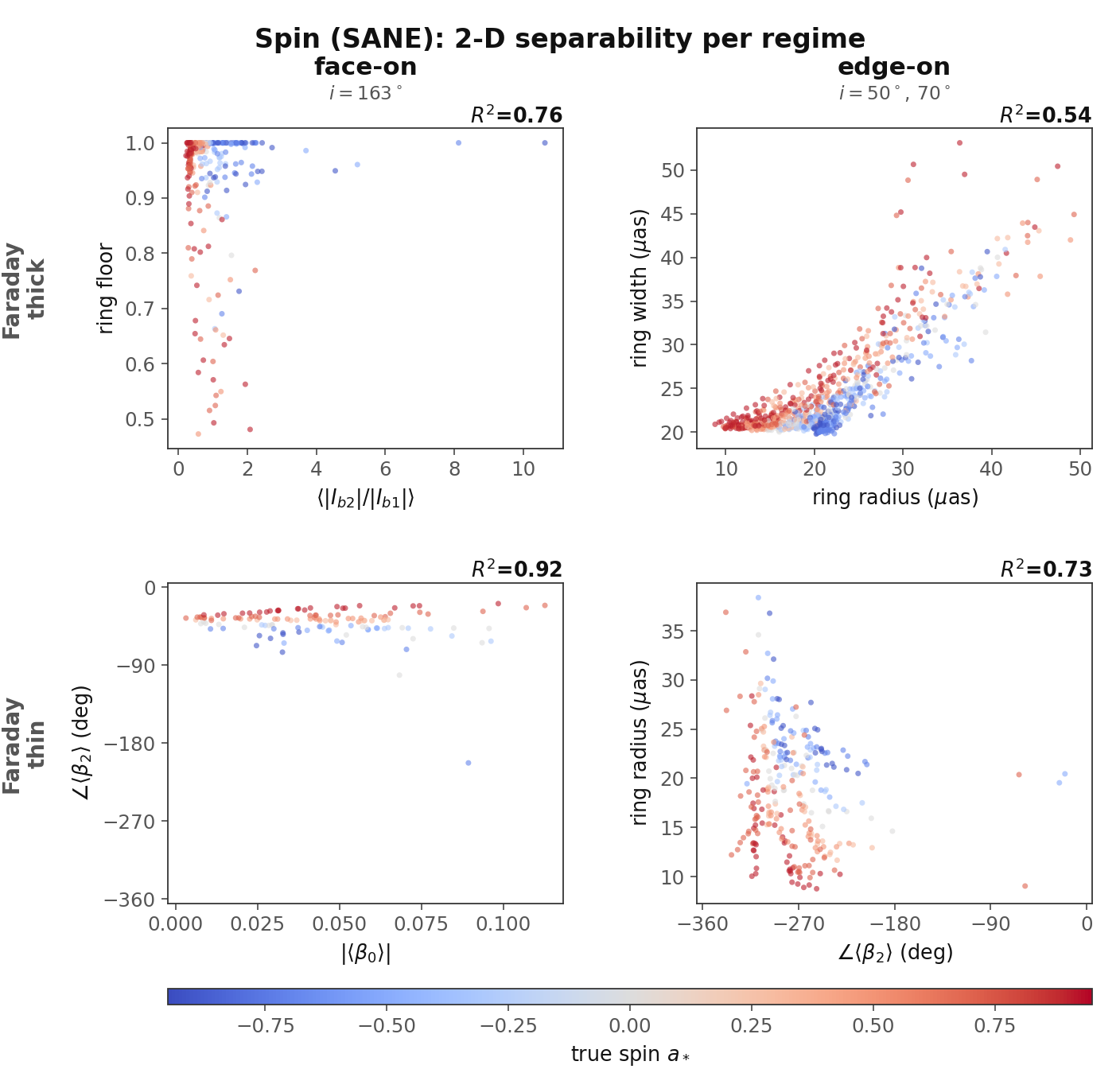}
    \caption{SANE models.}
    \label{fig:scattersane}
  \end{subfigure}
  \caption{Spin separability within each physical regime (inclination $\times$ Faraday depth), laid out as in Figure~\ref{fig:scatterstate} but colored by true spin $a_*$, as in Figure~\ref{fig:spinbyeye}. All pairs use only quantities independent of the sky orientation of the spin axis. Face-on cells
  show the $i=163^\circ$ black hole spin axis only: $i=17^\circ$ and $i=163^\circ$ view opposite spin-axis directions and yield mirror-reflected phase patterns, a symmetry the edge-on angles do not have. The quoted $R^2$ use both face-on views. \textbf{(a)} MAD models: wherever Faraday-thin, spin stratifies in the frame-dragging phase $\angle\langle\beta_2\rangle$ ($R^2=0.96$ face-on, $0.93$ edge-on), the median phase running from $-254^\circ$ at $a_*=-0.9$ to $-39^\circ$ at $a_*=+0.9$. The Faraday-thick edge-on cell retains only a weak morphological trend ($R^2=0.53$). \textbf{(b)} SANE models: in the Faraday-thin face-on cell, $\angle\langle\beta_2\rangle$ orders with spin in the same sense as for the MADs but over only $\sim$30$^\circ$ (from $\approx-56^\circ$ at $a_*=-0.9$ to $\approx-26^\circ$ at $a_*=+0.9$) rather than the MADs' $\sim$215$^\circ$. Because the scatter at fixed spin is small, spin remains recoverable ($R^2=0.92$). Faraday depth thus determines whether the polarization phase carries spin. The Faraday-thick cells lose this ordering and fall back to intensity ring morphology ($R^2=0.76$ and $0.54$).}
  \label{fig:regimescatterspin}
\end{figure*}

The two-dimensional separability of every regime cell is shown in Figures~\ref{fig:scatterstate}, \ref{fig:scattermad}, and \ref{fig:scattersane}.

The accretion state is organized by inclination. Face-on, the states separate cleanly on the low-order polarization modes alone: the amplitudes $\langle|\beta_1|\rangle$ and $|\langle\beta_2\rangle|$ where the flow is optically thin, and $\langle|\beta_2|\rangle$ with its phase $\angle\langle\beta_2\rangle$ where it is optically thick (AUC $=0.98$ and
$1.00$). The median $|\langle\beta_2\rangle|$ of MADs is $0.22$ face-on, against $0.05$ for SANEs. Edge-on, the MAD median falls to $0.17$
(SANE $0.02$). The Doppler-beamed crescent takes over, and the
total-intensity dipole amplitude $\langle|I_{b1}|\rangle$---which grows by $1.5$--$1.8\times$ from face-on to edge-on---becomes the leading state discriminator (AUC $=0.96$ at both optical depths). Inclination is therefore the axis that reshapes the state diagnostic (Figure~\ref{fig:scatterstate}).

Spin is organized by a different axis: the Faraday depth of the emitting plasma. We record the emission-weighted Faraday rotation depth of each model from the polarized transfer. We call a model Faraday-thick when its emission-weighted Faraday depth is $\geq1$ and Faraday-thin otherwise. Faraday depth is not itself an observable: it organizes the
physical regimes rather than serving as a predictor. A source is placed in its regime observationally through its accretion-state classification, its resolved linear-polarization fraction, and its multi-frequency depolarization. MADs are predominantly Faraday-thin (median Faraday depth $0.30$) while SANEs are Faraday-thick (median $10.1$; $0.86$ and $11.9$ before the ring-fit cut, which preferentially removes the most Faraday-thick sources; see also \citealt{2023ApJ...950...38E,2016A&A...586A..38M,2021ApJ...910L..13E,2020MNRAS.498.5468R}). This implies that Faraday rotation internal to the SANE flow scrambles the ordered EVPA pattern more strongly than in MADs. 

Faraday depth also grows steeply with accretion rate. Fitting the emission-weighted depth against $\fEdd$ within cells of fixed accretion state, spin, $R_\mathrm{high}$, inclination, and mass gives a median logarithmic slope of $1.51$ (16th--84th percentiles $1.47$--$1.55$), consistent in both states and with or without the selection cuts. This is the scaling expected for $n_e\propto\dot M$ and $B\propto\dot M^{1/2}$ at fixed electron temperature, which the $R$-$\beta$ prescription enforces at fixed $R_\mathrm{high}$; it is close to the lower limit of the range $3/2$ to $7/2$ derived by \citet{2018MNRAS.478.1875J}. Faraday depth is also larger for inclined views, where the cold, dense midplane crosses the line of sight \citep{2025ApJ...985...41Z, 2020MNRAS.498.5468R, 2024ApJ...964L..26E}.

Wherever the source is Faraday-thin, spin is read from the frame-dragging phase $\angle\langle\beta_2\rangle$ \citep{2026ApJ...997..113W}, at $R^2 = 0.96$ and $0.93$ for face-on and edge-on MADs (Figure~\ref{fig:scattermad}). The face-on pair is the $\beta_2$ plane of Figure~\ref{fig:spinbyeye}. Even for the rarer Faraday-thin SANEs, $R^2$ reaches $0.92$ (Figure~\ref{fig:scattersane}). SANEs order spin in the same sense as the MADs but across a narrow range of phase. Wherever the source is Faraday-thick, the polarization channel gets worse. The amplitude $|\langle\beta_2\rangle|$ anti-correlates with Faraday depth (Pearson $r=-0.63$ for MADs and $-0.80$ for SANEs against log Faraday depth; Figure~\ref{fig:faraday}), as also found for the EHT library of M87* \citep{2021ApJ...910L..13E}. 

MAD spin recovery from the polarization phases falls from $R^2=0.90$ in the Faraday-thinnest third of MADs to $0.82$ and then $0.45$ as the Faraday depth increases. Face-on, the phase still carries spin at a reduced $R^2=0.86$. If the direction of the spin axis is known, $\angle\langle\beta_1\rangle$ becomes usable and raises this to $R^2=0.97$. Edge-on, and for SANEs at either inclination, spin survives only in the total-intensity ring morphology (ring radius, width, and floor, and the intensity-mode ratio $\langle|I_{b2}|/|I_{b1}|\rangle$; $R^2 = 0.53$--$0.76$). The polarization-versus-morphology spin route is therefore controlled by Faraday depth. The MAD/SANE distinction and the source mass are found to be proxies for it.

We adopt Faraday depth as an axis rather than more readily available quantities like mass for three reasons. First, Faraday rotation internal to the flow is what
scrambles the ordered EVPA and erodes the rotationally symmetric polarization pattern. In contrast, mass only correlates with depolarization indirectly through its effect on the plasma density and line-of-sight field that set the Faraday depth at fixed observing frequency. Second, it unifies the picture across both states and both inclinations. A single Faraday depth threshold near unity governs whether the polarization channel survives. Faraday-thin SANEs recover spin like MADs
(Figure~\ref{fig:scattersane}) while Faraday thickness weakens the channel for face-on MADs and removes it for edge-on MADs. These distinctions cannot be as easily expressed by a split based on state or mass. Third, mass is a coarse proxy. At fixed mass, the Faraday depth still ranges over orders of magnitude with electron temperature, accretion rate, and spin. Splitting MADs by inclination alone makes edge-on spin look degraded ($R^2=0.70$, against $0.89$ face-on), when the degradation is a Faraday effect. Faraday-thin edge-on MADs recover at $R^2=0.93$, essentially the face-on value, and only the Faraday-thick ones fall to $0.53$. The same pair, $|\langle\beta_2\rangle|$ and $\angle\langle\beta_2\rangle$, is the best predictor in all three cells.

This map can also explain M87* (\S\ref{sec:M87validation}). M87*'s low polarization places it near or below the face-on $|\langle\beta_2\rangle|$ boundary (Figure~\ref{fig:boundary}), so the two-feature diagnostic is marginal ($P(\mathrm{MAD}) = 0.88$ and $0.07$ for 2017 and 2018). Given M87*'s mass and viewing geometry, the fuller observable set restores a confident MAD for 2017, while the extreme depolarization of 2018 keeps the state ambiguous (Figure~\ref{fig:m87priors}). This is the epoch where M87* is pushed hardest toward Faraday-thick, SANE-like behavior.

Read this way, the recovery is not opaque. Within each regime, an interpretable pair identifies the physical channel that carries the signal: $|\langle\beta_2\rangle|$ face-on and $\langle|I_{b1}|\rangle$ edge-on for the state, and, for spin, $\angle\langle\beta_2\rangle$ where the plasma is Faraday-thin and ring morphology where it is Faraday-thick. The full
model's permutation importances  (Tables~\ref{tab:imp_grouped} and \ref{tab:imp_full}) differ
from this list because permutation importance divides credit among redundant observables. One caveat from the
selection cut is that the \texttt{divmin} requirement preferentially removes the most Faraday- and
optically thick sources (\S\ref{sec:optthick}), so the Faraday-thick regime is characterized
only over its fittable subset.

\subsection{Recovery from limited epochs} \label{sec:epochs}

\begin{figure}[htbp]
  \centering
  \includegraphics[width=\columnwidth]{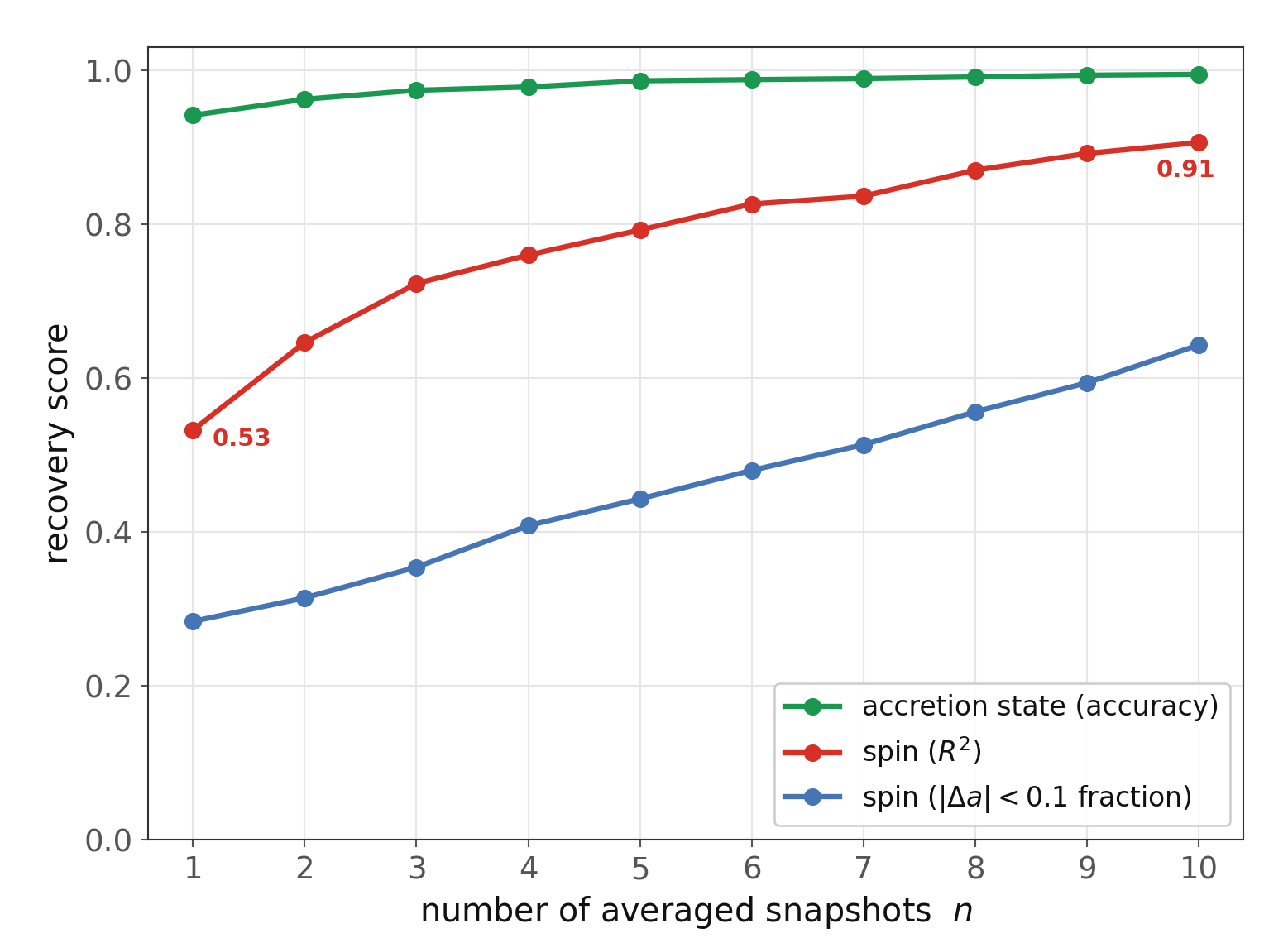} 
\caption{Recovery of accretion state and spin from $n$ observing epochs. An $n$-epoch measurement is emulated by averaging a model's observables over $n$ of its ten snapshots (\S\ref{sec:nepoch}). The classifier and spin regressors are trained and tested on $n$-epoch averages of the same $n$. Cross-validation is performed over models; each of the 5384 parameter combinations falls in exactly one held-out fold (random 5-fold), and a held-out model is scored on ten different choices of which $n$ of its snapshots were observed. Each training model contributes a single $n$-epoch average, so the training set is the same size at every $n$ and the curves vary only with the number of epochs. The procedure is repeated for five independent choices of the training snapshots, then the scores are averaged. Green: accretion-state classification accuracy, $0.94$ from a single epoch and $0.99$ from six. Red: spin $R^2$, rising from $0.53$ at $n=1$ to $0.91$ at $n=10$. Blue: the fraction of models whose spin is recovered to within $|\Delta a|<0.1$ of its true value, rising from $0.28$ to $0.64$. At $n=10$, there is only one way to choose the snapshots, so the right-hand endpoint is the ten-snapshot time average used throughout the paper.}

  \label{fig:matchedn}
\end{figure}

The results so far use the ten-snapshot time average, but a horizon-scale campaign observes a source at only a few epochs. Figure~\ref{fig:matchedn} shows how state and spin recovery converge with the number of averaged epochs $n$ (\S\ref{sec:nepoch}). Each curve is pooled over MAD and SANE states at all inclinations.

The accretion state is recoverable from essentially a single epoch. Classification accuracy is $0.94$ at $n=1$ and above $0.97$ from three epochs. This follows from the state being carried by the low-order polarization structure (\S\ref{sec:accretionstate}), which is already well defined in one snapshot. Spin, in contrast, requires averaging more. The pooled spin $R^2$ climbs from $0.53$ at $n=1$ to $0.91$ at $n=10$, and the fraction of sources whose spin is pinned to within $|\Delta a|<0.1$ of its true value grows from $0.28$ to $0.64$.

These curves hold the training set to one $n$-epoch average per model, so that only the number of epochs changes. Two other choices affect the result, and neither requires additional ray tracing. The first is whether the library is matched to the campaign. Training once on ten-snapshot averages and applying the result to $n$-epoch data costs little beyond two epochs; the two schemes agree to within the draw-to-draw scatter from $n=3$ on. However, matching matters more in the single- and two-epoch limit, where spin recovery falls from $R^2=0.53$ to $0.38$ at $n=1$ and from $0.65$ to $0.57$ at $n=2$. The second important choice is how many $n$-epoch averages each library model contributes. Supplying all ten choices of $n$ snapshots rather than one raises spin recovery at every $n$: from $0.53$ to $0.78$ at $n=1$, and from $0.83$ to $0.91$ at $n=6$. Drawing more training averages from the same library therefore matters more than matching the training scheme to the campaign.

\begin{figure}[htbp]
  \centering
  \includegraphics[width=\columnwidth]{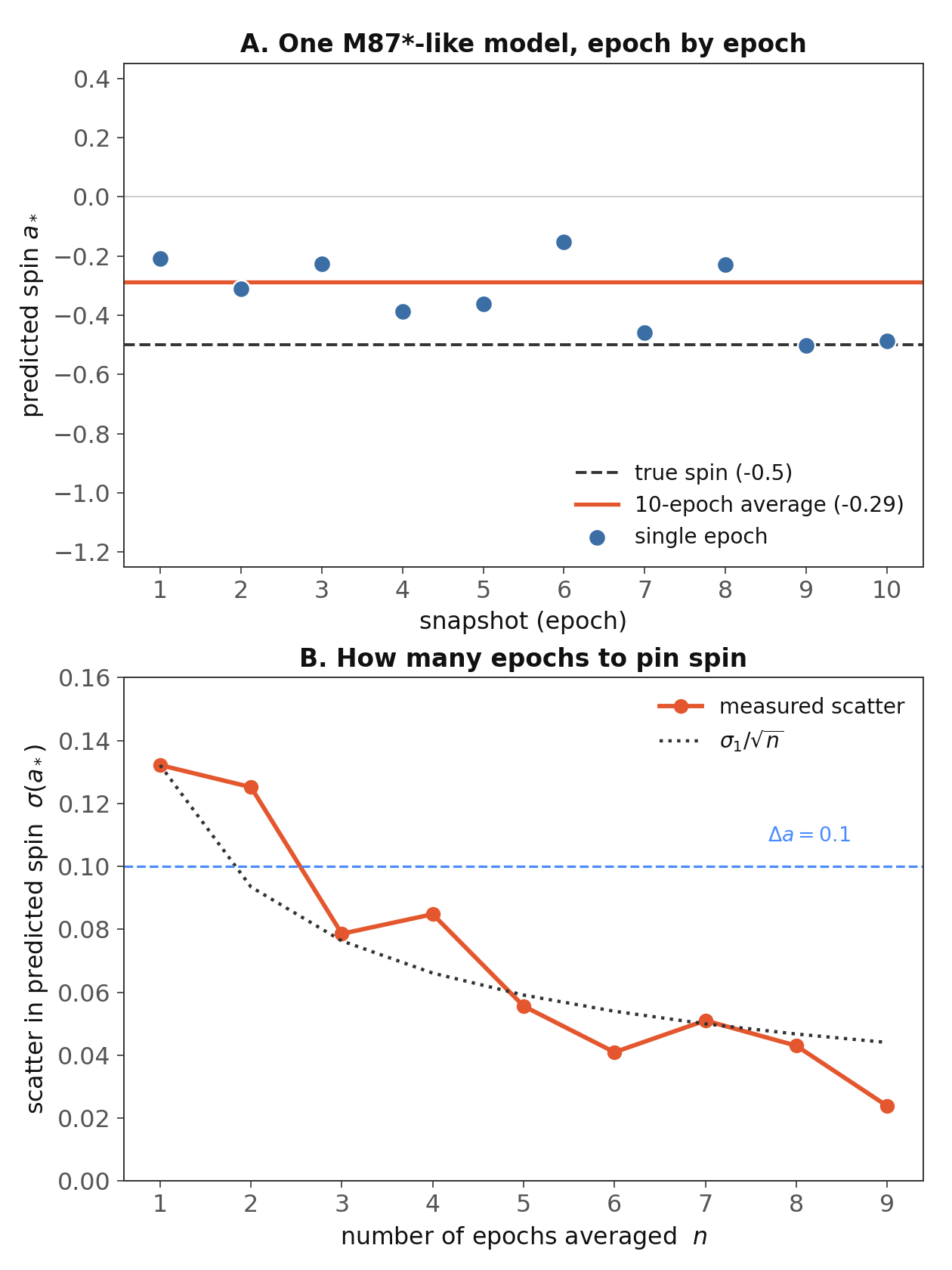}
  \caption{Epoch-to-epoch behavior of the spin recovery for one M87*-like model (a face-on MAD, true $a_*=-0.5$), using orientation-free observables. (A) The spin predicted from each individual epoch (points) scatters by $\sigma\approx0.12$ and stays retrograde in every epoch. However, their mean, $-0.33$, falls short of the true value (dashed), and the ten-epoch estimate (orange) does not close that gap. (B) The scatter in the predicted spin falls, with noise, as the number of averaged epochs $n$ increases (dotted: $\sigma_1/\sqrt{n}$); $n=10$ is omitted because a single ten-snapshot average has no scatter by construction. For each $n$, predictions are out-of-sample from a regressor trained on $n$-epoch averages of the other models.}
  \label{fig:stability}
\end{figure}

Averaging suppresses the turbulent scatter in each observable: as epochs are combined, the MAD and SANE classes pull apart in the two-feature plane of Figure~\ref{fig:boundary} and the spin bands of Figure~\ref{fig:spinbyeye} sharpen toward their time-averaged loci (Figure~\ref{fig:scattern}, Appendix~\ref{app:scattern}). In addition, it opens the gap between the coherently and incoherently averaged amplitudes, which a single snapshot does not have ($|\langle\beta\rangle|=\langle|\beta|\rangle$). What it does not do is correct a consistent offset. Figure~\ref{fig:stability} shows both effects for one M87*-like model (a face-on MAD with true $a_*=-0.5$). Its single-epoch spin estimates are retrograde in every epoch and scatter by $\sigma\approx0.12$, and that scatter shrinks roughly as $\sigma_1/\sqrt{n}$ as epochs are combined. However, their mean, $-0.33$, falls well short of the true value. The ten-epoch estimate, $-0.29$, is no closer to it. Across the 17 models in our sample that share this model's accretion state, spin, mass, and inclination, the ten-epoch estimate is $a_*=-0.39\pm0.11$. Averaging epochs therefore sharpens a spin estimate without moving it toward the true value, leaving it short of the full retrograde magnitude. This caveat carries into our analysis of M87* (\S\ref{sec:M87validation}).

The epoch counts translate into an observing cadence determined by the source mass. Independent epochs must be separated by at least the turbulence correlation time, $\tau_\mathrm{corr}\sim$ a few hundred $GM/c^3$, or a few dynamical times at the innermost stable orbit. In physical units, this is $\sim2$--$6$ months for an M87*-mass black hole but only $\sim1$--$3$ hours for a Sgr A*-mass one. The single epoch that suffices for the accretion state is therefore immediately available for any target, whereas the six epochs that bring the spin $R^2$ above $0.8$ correspond to a multi-year monitoring campaign for M87* and a night or two for Sgr A*.

\subsection{Application on M87*} \label{sec:M87validation}

\begin{table}[htbp]
\centering
\caption{The nine M87* observables and the reported ranges used as inputs, from
\citet[Table~2]{2025A&A...704A..91E}.  The polarimetric ranges for 2017 originate in
\citet[Table~2]{2021ApJ...910L..12E}. The fractions $m_\mathrm{net}$ and $m_\mathrm{avg}$ are written $|m|_\mathrm{net}$ and $\langle|m|\rangle$ in the EHT papers. Each Monte Carlo draw samples every quantity
uniformly within its epoch's range.\label{tab:m87obs}}
\begin{tabular}{lcc}
\toprule
observable & 2017 & 2018  \\
\midrule
$m_\mathrm{net}$ (\%)          & 1.0--3.7   & 0.2--2.2  \\
$m_\mathrm{avg}$ (\%)         & 5.7--10.7  & 2.0--3.6   \\
$|\beta_1|$ (\%)                 & 1.6--4.0   & 0.5--2.1  \\
$|\beta_2|$ (\%)                 & 4.0--7.0   & 0.5--2.0   \\
$\angle\beta_2$ (deg)            & $-163$ to $-127$ & $-156$ to $-99$ \\
$|I_{b1}|$                       & 0.15--0.22 & 0.21--0.32 \\
ring diameter ($\mu$as)          & 42.0--46.4 & 40.7--44.4  \\
$F_\mathrm{com}$ (Jy)            & 0.40--0.67 & 0.40--0.72 \\
\midrule
$|\beta_2|/|\beta_1|$            & \multicolumn{2}{c}{derived from the $|\beta_1|$ and $|\beta_2|$ rows} \\
\bottomrule
\end{tabular}
\end{table}

Finally, we apply the framework to M87* itself. The EHT reports nine of our observables for the 2017 and 2018 epochs: the net and resolved linear-polarization fractions, $|\beta_1|$ and $|\beta_2|$ and their ratio, the quadrupole phase $\angle\beta_2$, the crescent amplitude, the ring size, and the compact flux density. We train separate classifiers and regressors on these nine alone, using the same library, labels, and gradient-boosted models as in \S\ref{sec:cv}. The dipole phase $\angle\beta_1$ is also reported but is excluded, as it is not invariant under sky rotation (\S\ref{sec:obsvector2}).
Because the library observables are measured at the EHT's $20\,\mu$as resolution (\S\ref{sec:imagegen}), M87*'s published values enter as reported.

\begin{figure}[htbp]
  \centering
  \includegraphics[width=\linewidth]{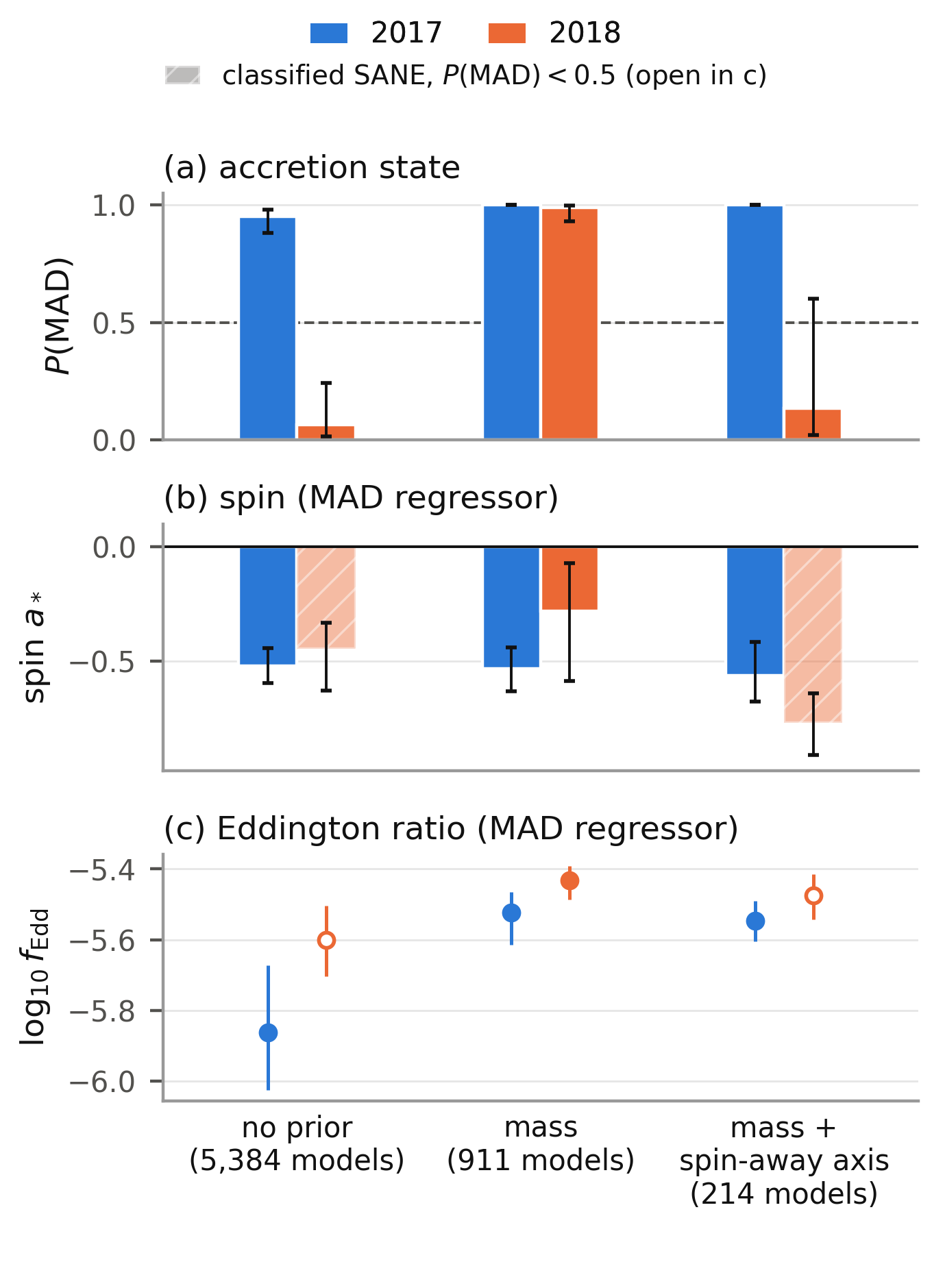}
  \caption{M87* recovery under increasing prior information using the nine observables reported by the EHT. Groups are the training sets---full library; M87*'s mass; mass and the spin-away viewing angle ($i=17^\circ$ for $a_*<0$ and $163^\circ$ otherwise)---with the number of library models in each. Each epoch is scored by models trained on single-snapshot library values. Bars and points are medians, and whiskers are the 16th--84th percentiles of the Monte Carlo over the measurement ranges. (a) MAD probability (dashed: 0.5). (b) Spin and (c) Eddington ratio from the MAD regressors. Hatched bars and open points mark epochs that classify as SANE.}
  \label{fig:m87priors}
\end{figure}

Each EHT epoch spans a few days, far shorter than M87*'s turbulence correlation time, so it samples a single snapshot of the flow. Following \S\ref{sec:epochs}, we train on single-snapshot library values, each model contributing its ten snapshots, rather than on time averages. We analyze the two epochs separately and do not combine them. We propagate the reported measurement ranges through these models by Monte Carlo and compare three training sets (Figure~\ref{fig:m87priors}): the full library (5384 models); the library restricted to M87*'s dynamically measured mass, $6.2\times10^9\,M_\odot$ (911); and, additionally, to the viewing angle for which the black hole spin points away from Earth (214), as inferred by the EHT from M87*'s jet and the southern brightness peak of its ring. We call this the spin-away axis. Importantly, this is not a single inclination since the spin-away view is $i=17^\circ$ for retrograde models and $i=163^\circ$ otherwise.

Without any prior, the framework places M87* at $29^\circ$--$33^\circ$ from its axis, a value close to the library's face-on views ($17^\circ$) rather than its inclined ones ($50^\circ$ and $70^\circ$). It does not recover the mass, which it underestimates by a factor of $\sim$7--60 ($\log_{10}M_\mathrm{BH}\approx8.0$--$9.0$ against $9.8$). The reason may be that mass enters our images only through the plasma density (\S\ref{sec:imagegen}). Correspondingly, the accretion state is uncertain, with only 2017 classifying as MAD ($P(\mathrm{MAD})=0.95$). The recovered Eddington ratio is stable across epochs and priors, $\log_{10}\fEdd\approx-5.4$ to $-5.9$ (Figure~\ref{fig:m87priors}c).

With the mass fixed, both epochs classify as magnetically arrested with high confidence ($P(\mathrm{MAD})=1.00$ and $0.99$), consistent with the EHT interpretation. Restricting further to the spin-away axis leaves 2017 confidently MAD ($1.00$), but 2018 falls to $0.13$. The classification depends on using the full reported observable set. Omitting the compact flux and the quadrupole phase lowers 2017's unconditioned
$P(\mathrm{MAD})$ from $0.95$ to $0.67$ and, with the mass and spin-away axis fixed, moves its recovered spin from $a_*=-0.56$ to $-0.30$.\footnote{The result is insensitive to the width of the compact-flux interval. Of the nine observables, $F_\mathrm{com}$ is the only one the EHT does not constrain directly as the array lacks the
intermediate baselines needed to fix the emission on $\lesssim100\,\mu$as scales. \citet{2024A&A...681A..79E} recover values anywhere from $0.3$ to $1.1$\,Jy. Drawing the flux uniformly from that range for every epoch, in place of the narrower per-epoch intervals of Table~\ref{tab:m87obs}, leaves every classification unchanged and shifts every spin estimate by less than $0.02$.}

The 2018 epoch is the one the framework cannot pin. Among the 1620 single-snapshot MAD images in the library at M87*'s mass and viewing geometry, the least polarized has $m_\mathrm{avg}=3.9\%$. M87* in 2018 measured $2.0$--$3.6\%$, entirely below that floor. This is the same tension the EHT reports from its own libraries. After convolution with a
$20\,\mu$as beam, most of their MAD models are too ordered to match M87*: they exceed the measured upper bound $m_\mathrm{avg} = 10.7\%$ \citep{2021ApJ...910L..13E}. Our MADs at M87*'s mass and geometry sit on the same boundary since our fifth percentile is $10.3\%$. We therefore read the 2018 result not as evidence that M87* was a SANE. Instead, it points to the tension also reported by the EHT. The MAD floor is set by the corner of the library with the coldest electrons and highest accretion rates ($R_\mathrm{high}=160$, $\fEdd\geq1.7\times10^{-6}$). This is also the regime where the Faraday depth is largest and the ordered polarization is most strongly scrambled (\S\ref{sec:regimemap}). Even there, the emission remains more polarized than M87* in 2018. Reconciling that epoch with a magnetically arrested flow requires colder electrons, stronger internal Faraday depolarization, or physics absent from the library \citep{2021ApJ...910L..13E}.

Conditioned on a MAD state, every epoch under every prior returns a retrograde spin. With the mass and spin-axis direction both fixed, we obtain $a_*=-0.56\,[-0.68,-0.42]$ for 2017, with $-0.77\,[-0.91,-0.64]$ for 2018 conditional on a state the classifier disfavors. At M87*'s mass and viewing geometry, the MAD distribution of $\angle\beta_2$ spans only $\sim$116$^\circ$ between its 16th and 84th percentiles, against $\sim$215$^\circ$ across the spin range in the Faraday-thin face-on cell where the diagnostic is established (\S\ref{sec:regimemap}). Taken alone, each epoch's measured phase window implies $a_*\approx-0.5$. The phase constrains the sign robustly but the magnitude not as much in this corner of the grid.

We note two limitations. First, the library models only the Faraday rotation internal to the accretion flow (\S\ref{sec:limitation}). Second, each epoch is a single snapshot. Single-epoch spin recovery reaches $R^2=0.53$ against $0.91$ for ten epochs. Also, single-epoch estimates fall short of the true spin magnitude (\S\ref{sec:epochs}; Figure~\ref{fig:stability}). If that tendency carries over to the validation of M87*, its spin may be more retrograde than the values quoted here.

\section{Discussion} \label{sec:discussion}

Our results establish that the accretion state and spin are recoverable from horizon-scale polarimetry across a broad population. However, several limitations bound that claim and define a path toward a realistic inference pipeline.

\subsection{Inclination} \label{sec:inclination}

The library samples only four inclinations, and the observables depend strongly on viewing angle, so a flexible model cannot generalize to a viewing angle absent from its training set. Holding out each inclination in turn drags down spin (from $R^2 = 0.89$ to $0.48$) and $\fEdd$ (from $0.87$ to $0.71$), while the accretion-state classification is essentially unaffected (AUC $1.00 \to 0.99$).

Our results therefore do not require the inclination to be known, since it is never an input and the model infers it from the observables, but they do assume the source is viewed close to an angle the library samples. Applying the framework to a real source thus requires either a denser inclination grid or an external constraint, such as a resolved jet, that places the viewing angle near a sampled one. We impose such a constraint for M87* (\S\ref{sec:M87validation}). The regime analysis of \S\ref{sec:regimemap} needs only a coarse face-on/edge-on split. Within either, the spin channel is governed by Faraday depth, while inclination reshapes the state diagnostic. For instance, the face-on rotational symmetry $|\langle\beta_2\rangle|$ gives way to $\langle|I_{b1}|\rangle$. The strong inclination dependence of the total-intensity brightness asymmetry, exploited by \citet{2022ApJ...924...46M} as an inclination probe, is the same effect that makes inclination informative within the grid but not beyond it. It is also the degradation that \citet{2025ApJ...985...41Z} identify as complicating spin inference for inclined sources. They suggest that $\beta_2$-based spin readings are most trustworthy where $\beta_2$ dominates the polarization ($i\lesssim40^\circ$). Our full-vector recovery of edge-on MAD spin ($R^2=0.94$) shows that other observables carry spin where $\beta_2$ alone does not.

\subsection{Limitations}  \label{sec:limitation}

Our recoveries are conditional on the physics baked into the training library. We use a single GRMHD library \citep{2022MNRAS.511.3795N}, a thermal $R$-$\beta$ electron prescription \citep{2016A&A...586A..38M}, and a specific ten-snapshot sampling of each run. Systematic differences between GRMHD codes are a relevant concern. Comparisons show that the fluid and polarized-transfer codes agree closely \citep{2019ApJS..243...26P, 2023ApJ...950...35P}, so divergent inferences may come from the initial field geometry, resolution, duration, or electron prescription. Our grid holds the magnetic field polarity fixed relative to the disk angular momentum, but \citet{2023ApJ...957L..20E} show that this matters specifically for our spin diagnostic: reversing the polarity shifts the $\angle\beta_2$ distribution. They caution that the effect may weaken once spin is sampled more densely than the few values they used. A non-thermal electron population or tilted-disk geometries could likewise shift the mapping from observables to parameters. This caveat is not unique to our approach. \citet{2026ApJ...997..113W} similarly note that field geometries departing from GRMHD MAD values increase the $\angle\beta_2$--spin degeneracy. They also note that their framework is least applicable to SANE flows. More broadly, all 10{,}080 of our models descend from 18 GRMHD runs in a single library \citep{2022MNRAS.511.3795N}. A cross-library test---training here and predicting on an independently generated library---is an important check we have not performed. We highlight this as future work.

In addition, the current reported uncertainties propagate only observational error, obtained by sampling the reported measurement bounds on M87*'s observables. This is the same approach taken by \citet{2023MNRAS.520.4867Q}, whose posteriors are ``generated by sampling uncertainty bounds on EHT observations''. A complete pipeline should fold in model uncertainty, i.e., the intrinsic scatter of the observables across the library at fixed physical parameters. This could be done through bootstrap resampling of the kind \citet{2025A&A...698A..62J} ``combine with [their] \textsc{Zingularity} networks to perform GRMHD parameter inference with a robust uncertainty estimation''. Alternatively, Bayesian inference can incorporate the observational uncertainty distributions directly, a direction that  \citet{2023MNRAS.520.4867Q}  likewise highlight as promising for polarimetric data. We leave such treatments to future work: the M87* spin interval in \S\ref{sec:M87validation} would then reflect the true model spread rather than measurement error alone. 

A further limitation is that the library models only the Faraday rotation internal to the accretion flow \citep{2020MNRAS.498.5468R}. A uniform external screen between the source and Earth rotates every EVPA by
the same angle, leaving all amplitudes and $m_\mathrm{avg}$ unchanged while shifting every $\beta$-mode phase by twice that angle. This can displace $\angle\beta_2$ and hence the inferred spin.

Finally, our density normalization is applied per snapshot. Each of a model's ten snapshots is rescaled so that it carries the target Eddington ratio exactly. This suppresses the variability of the accretion rate of the flow. Thus, the turbulent scatter we measure in \S\ref{sec:epochs} is likely a lower bound on real epoch-to-epoch scatter.

\subsection{Optically thick regime} \label{sec:optthick}

The total-intensity ring fit is not always well posed, and this bounds the results we report. The $m$-ring quality cut (\texttt{divmin}) discards 18\% of otherwise-detectable models, and the discarded models are not a random subset. The fit fails preferentially where the flow becomes optically and Faraday thick, so the image ceases to show a clear ring-like emission morphology. The failure fraction rises with accretion rate---from $\lesssim2\%$ at $\fEdd\le5.6\times10^{-8}$ to 41\% at $\fEdd=5.6\times10^{-6}$. It also rises with decreasing mass (36\% at $4\times10^{6}\,M_\odot$ versus 1.5\% at $6.2\times10^{9}\,M_\odot$), reaching 64\% among the models with $M_\mathrm{BH}\leq4\times10^{7}\,M_\odot$ and
$\fEdd\geq1.7\times10^{-6}$ (79\% in the single most extreme cell, $4\times10^{6}\,M_\odot$ at $\fEdd=5.6\times10^{-6}$). The mass trend acts through plasma density rather than angular size as the library fixes $D\propto M_\mathrm{BH}$. That way, the low-mass
rings are, if anything, slightly larger (median radius $25.1$ versus $21.9\,\mu$as), and their higher failure rate cannot be read as an angular-resolution effect. 

Another limitation is not caught by the \texttt{divmin} cut. The fitted azimuthal profile is not constrained to be non-negative, and for $53\%$ of the models that pass the cut, the fitted profile dips below zero over part of the azimuth (Appendix~\ref{app:obsvector}). Because
\texttt{divmin} measures a normalized cross-correlation, it is insensitive to a negative
lobe, so passing the cut does not certify that the fitted ring is physical. We therefore use
$|I_{b1}|$ as an empirical measure of brightness asymmetry rather than as a ring brightness
profile. This suffices for parameter recovery provided that it orders images correctly by asymmetry; tree ensembles split on thresholds and are invariant under monotonic transformations of a feature. 

The recoverability we report is therefore conditional on a fittable ring. It is an optimistic bound over the well-behaved majority of the library, while the brightest, most rapidly accreting, lowest-mass sources are under-represented. The polarimetric $\beta$-mode observables are computed directly from the image and do not require this cut, so they remain available in the failing corner. It is the ring-morphology features, which rescue SANE spin (\S\ref{sec:regimemap}) and provide the total-intensity route to the accretion state, that are lost there.

Scoring the polarimetric vector alone on the $1203$ models that pass the flux cut but fail \texttt{divmin}, the accretion state remains recoverable at AUC $=0.993$, against $1.000$ on the models that pass both cuts. The state result is therefore not an artifact of restricting to fittable rings. However, spin is affected: recovery falls from $R^{2}=0.795$ to $0.594$ in the same comparison, as expected since the ring morphology that carries SANE spin (\S\ref{sec:regimemap}) is made unavailable. The spin figures we quote are thus optimistic for this corner, while the state classification is not. The discarded models are uniformly distributed over inclination ($26\%$, $25\%$, $25\%$, $24\%$ across $i=17^\circ,50^\circ,70^\circ,163^\circ$, respectively). This confirms that the cut is driven by optical depth through mass and accretion rate rather than by viewing geometry.

One question remains open: does a ring model better suited to the optically thick regime (fit in a separate dedicated study) recover usable morphology where the fiducial $m$-ring does not? Characterizing inference in this regime is a target for future iterations of this program.

\subsection{Circular polarization} \label{sec:CP}

Circular polarization is most useful for the accretion rate once the mass is externally known. We re-score $\fEdd$ recovery (same random 5-fold cross-validation) with and without the two circular polarization observables $v_\mathrm{net}$ and $v_\mathrm{avg}$, varying what is treated as known.
 
With the mass free, removing circular polarization lowers $R^2_{\log}$ only from $0.869$ to $0.839$ because total flux and ring size proxy the accretion rate through the input product
$M_\mathrm{BH}\dot{M}$. Once the mass is known, that proxy is closed off, and circular polarization contributes a small gain. Removing it lowers $R^2_{\log}$ from $0.958$ to $0.894$, and from $0.935$ to $0.890$ when the viewing angle is fixed as well.\footnote{The scores with the viewing angle fixed are lower than with the mass alone, which is an effect of the training set. Here, ``known'' means the library is restricted to models carrying that value, so fixing the viewing angle cuts the training set from 911 models (M87*'s mass, all four inclinations) to 214 (M87*'s mass at $i=163^\circ$). The lost data outweigh what the inclination adds. At equal training-set size, 214 models drawn at random from the mass-restricted library give $R^2_{\log}=0.91\pm0.01$, against
$0.935$ when those 214 instead share M87*'s inclination. This set of 214 is a different set of models from the spin-away restriction in \S\ref{sec:M87validation}, which draws on both face-on inclinations.}

For the accretion state, circular polarization is a weak stand-alone discriminator (AUC $=0.77$ from $v_\mathrm{net}$ and $v_\mathrm{avg}$ alone). This coexists with its appearance as the single highest-importance state feature in Table~\ref{tab:imp_full}. Circular polarization is thus the model's most leveraged predictor when present yet not necessary. Removing it alone leaves the state at AUC $=0.999$, and removing it together with the total flux leaves $0.997$ (Table~\ref{tab:ftot}).

The physical basis for this channel is that circular polarization tracks the same quantity that organizes our spin regimes. Circular polarization in these flows is produced largely by Faraday conversion of linear polarization, whose efficiency rises with the Faraday conversion depth \citep{2021MNRAS.505..523R, 2024ApJ...972..135J}. Because our SANE models are systematically Faraday thicker than our MADs (\S\ref{sec:regimemap}), they generate more circular polarization, and this is what separates the states. \citet{2024ApJ...972..135J} find the same ordering in an independent library: their MAD models lie almost entirely within $|v_\mathrm{net}|<2\%$ while their SANE models reach $|v_\mathrm{net}|\gtrsim4\%$. 

These results are consistent with \citet{2025A&A...698A..62J}, who find that the magnetic-field polarity, as imprinted on circular polarization, is only weakly constrained by the 2017 EHT data. Our idealized library shows the same channel is weak even before instrumental limitations. The EHT's own analysis reports a detection of nonzero circular polarization in M87* but can constrain only its unresolved level, placing an upper limit of $3.7\%$ on the resolved fraction \citep{2023ApJ...957L..20E}.

One caveat is that our library is initialized with a single magnetic-field polarity, so we cannot test the polarity constraint of \citet{2025A&A...698A..62J}. A source of reversed polarity would fall outside the training distribution of our signed circular-polarization features. The linear-polarization quantities are less directly affected: the intrinsic synchrotron EVPA is perpendicular to the projected field and so is less sensitive to the sign of $\mathbf{B}$.
The observed values are not protected, however, because the Faraday rotativity $\rho_V$ is linear in the line-of-sight field and reverses with it, shifting $\angle\beta_2$ (\S\ref{sec:limitation}).

\subsection{Recovered M87* spin}

The retrograde spin our framework returns for M87* should be read in the context of unsettled literature. Several independent lines of work favor a retrograde M87*. \citet{2023MNRAS.520.4867Q}, from a MAD-only random-forest analysis of polarimetric observables, infer $a_* \approx -0.5$ to $-0.7$ with large $R_\mathrm{high}$. This corroborates both our sign and our depolarized MAD/high-$R_\mathrm{high}$ placement. \citet{2025A&A...698A..62J}, inferring parameters from the full EHT Stokes visibilities with Bayesian neural networks, independently favor a retrograde, large-$R_\mathrm{high}$ MAD for M87*. They argue that the true value lies at $-0.94 < a_* < -0.5$. This contains our value ($a_*\approx-0.56\,[-0.68,-0.42]$ for 2017, the epoch that classifies as a MAD;
Figure~\ref{fig:m87priors}b). That two methods as different as full-visibility neural networks and our interpretable tree models converge on the same retrograde, cold-electron MAD is reassuring.

Furthermore, \citet{2025A&A...693A.265E} find that more turbulent retrograde models better explain M87*'s multi-epoch images, and a nonzero magnitude is favored by \citet{2026ApJ..1000..231B} whose total-intensity ring-asymmetry analysis marginally disfavors $|a_*| \lesssim 0.2$. Pulling the other way, \citet{2026ApJ...997..113W} favor low-to-intermediate spin for M87* from $\angle\beta_2$. However, they use a prograde-only inflow model, so their result constrains the magnitude more than the sign. The literature thus spans intermediate retrograde to low prograde spins. This work's contribution is an independent polarization-based pipeline that classifies M87* as magnetically arrested in 2017 given its mass and favors a retrograde spin wherever it so classifies.

\subsection{Toward realistic inference} \label{sec:realistic}

The present analysis uses idealized GRMHD images blurred to the $20\,\mu$as analysis resolution (\S\ref{sec:imagegen}) and the full observable vector, with no thermal noise or calibration error. Several ingredients of a realistic pipeline are nonetheless in place. We restrict to source-intrinsic observables (excluding the ring centroid offset and capping the polarimetric decomposition at $m=2$) and rotation-invariant phases, and we quantify the cost of dropping the least reliable observables (total flux and circular polarization; Table~\ref{tab:ftot}, \S\ref{sec:CP}). The regime map (\S\ref{sec:regimemap}) also identifies the minimal interpretable observable pair that suffices in the relevant physical regime. 

The next step is to take into account observational effects like thermal noise and realistic source assumptions to produce uncertainties that combine observational and model error. Two routes can be explored: an automatically differentiable pipeline that admits linear error propagation and/or convolutional neural networks trained on images under an appropriate loss. These steps would convert the recoverability limits established here into an inference tool applicable to the diverse population that BHEX will image.

One can also ask for a phase diagnostic immune to an external Faraday screen. The only such combination available at $m\le2$ carries no spin information in the face-on geometry relevant to M87*. Thus, robustness to a Faraday screen will have to come from measuring it---for instance through multi-frequency depolarization (Appendix~\ref{app:invariants}).

Another central methodological question is how many azimuthal modes a given baseline can resolve. A mode of azimuthal order $m$ varies on an angular scale $2\pi r/m$ along a ring of radius $r$. Since resolving a sinusoid requires roughly two beam widths per period, the highest informative mode is $m \lesssim \pi r/\theta_\mathrm{beam}$. For our rings ($r\approx22\,\mu$as), this gives $m\approx3$ at the $20\,\mu$as analysis resolution and $m\approx11$ at BHEX's $\lesssim6\,\mu$as; superresolution may extend both by about a factor
of two. We therefore cap the feature set at $m=2$, which is conservative at $20\,\mu$as and costs little within our library.\footnote{Extending the polarimetric decomposition to $m\le5$ leaves the state classification unchanged (AUC $=1.000$). It also raises the pooled spin $R^2$ only from $0.892$ to $0.896$, the largest single gain being for SANE spin ($0.849$ to $0.860$).} Exploiting the higher orders BHEX would make accessible is an interesting goal for future analysis.

\begin{acknowledgments}
This work was conducted as part of the Black Hole Explorers program, which is supported by a generous gift by Mr. Michael and Dr. Amy Tuteur. This publication is funded in part by the Gordon and Betty Moore Foundation, Grant GBMF-12987. 
This work was also supported by the Black Hole Initiative, which is funded by grants from the John Templeton Foundation (Grant 63445) and the Gordon and Betty Moore Foundation (Grant GBMF-13526)---although the opinions expressed in this work are those of the author(s) and do not necessarily reflect the views of these Foundations. 
\end{acknowledgments}

\section*{AI Disclosure}
 The authors declare the use of generative AI in the research and writing process. According to the GAIDeT taxonomy \citep{Suchikova03042026}, the following tasks were delegated to GAI tools under full human supervision:
\begin{itemize}[nosep]
    \item code generation and optimization;
    \item visualization;
    \item reformatting;
    \item proofreading and editing.
\end{itemize}
The GAI tool used was Claude Code (Opus 4.8, 5, and 5.5). All AI-assisted text and code were reviewed and verified by the authors. Responsibility for the final manuscript lies entirely with the authors. GAI tools are not listed as authors and do not bear responsibility for the final outcomes.
\clearpage
\appendix
\counterwithin*{equation}{section}
\suppressfloats[t]

\section{Observable vector} \label{app:obsvector}

\begin{table*}
\centering
\caption{Observables extracted from each time-averaged image. The feature vector used for recovery comprises the polarimetric $\beta$ modes up to $m=2$, the polarization fractions, total flux, and ring morphology; the centroid offset $(\Delta x,\Delta y)$ is computed but excluded, as noted in the last row.}
\label{tab:obs}
\begin{tabular}{@{}l l p{0.5\textwidth}@{}}
\toprule
Family & Observable & Description \\
\midrule
Polarimetric $\beta$-modes & $\langle\lvert\beta_m\rvert\rangle,\ \lvert\langle\beta_m\rangle\rvert,\ \angle\langle\beta_m\rangle$ ($m=0$--$2$) & Incoherently and coherently time-averaged amplitude, and time-averaged phase, of the $m$-th azimuthal Fourier mode of the linear polarization $P=Q+iU$ \\
 & $|\beta_2|/|\beta_1|$ & Ratio of the quadrupole and dipole amplitudes \\
Linear polarization & $m_\mathrm{net}=\lvert\sum P\rvert/\sum I$ & Net (image-integrated) linear-polarization fraction; identical to the incoherent average $\langle|\beta_0|\rangle$, which is retained for completeness \\
 & $m_\mathrm{avg}=\sum\lvert P\rvert/\sum I$ & Resolved (average) linear-polarization fraction \\
Circular polarization & $v_\mathrm{net}=\sum V/\sum I$ & Net circular-polarization fraction \\
 & $v_\mathrm{avg}$ & Resolved (intensity-weighted) circular-polarization fraction \\
Total flux & $F_\mathrm{tot}$ & Compact flux density \\
Ring morphology & $|I_{b1}|$, $\angle I_{b1}$ & $m=1$ crescent (intensity dipole) amplitude and phase \\
(floored $m$-ring) & $|I_{b2}|$, $\angle I_{b2}$ & $m=2$ quadrupole (total-intensity analogue of $\beta_2$) amplitude and phase \\
& $|I_{b2}|/|I_{b1}|$ & Ratio of the two lowest-order intensity modes \\
 & radius, width, ellipticity, floor, PA & Ring size, thickness, ellipticity, central-depression depth, orientation \\
 \midrule
 Computed, not used & $(\Delta x,\Delta y)$ & Centroid offset\\
\bottomrule
\end{tabular}
\end{table*}

To compute polarimetric observables, the image is first blurred to the $20\,\mu$as analysis resolution (\S\ref{sec:imagegen}). The complex $\beta_m$ coefficients for $m=0$--$5$ are evaluated over the image normalized by the enclosed Stokes-$I$ flux; the azimuth $\varphi$ is measured east of north. Only $m\le2$ are retained as features. We also record the net and resolved linear-polarization fractions $m_\mathrm{net}=|\sum P|/\sum I$ and $m_\mathrm{avg}=\sum|P|/\sum I$, the corresponding circular-polarization fractions  $v_\mathrm{net}$ and $v_\mathrm{avg}$, and the total flux $F_\mathrm{tot}$.

Total-intensity morphology is characterized with a geometric ring fit---applied to the same $20\,\mu$as-blurred image regridded to a common $160\,\mu$as, $160$-pixel grid---using a floored $m$-ring model: a ring whose azimuthal brightness is expanded to the second Fourier mode (Equation~\eqref{eq:mring}). The ring is stretched to an ellipse, mixed with a filled elliptical floor component that sets the depth of the central depression, Gaussian-smoothed to a finite width, and allowed to rotate and shift. The radius, width, ellipticity, floor fraction, and centroid are bounded by physically motivated priors, while the asymmetry coefficients are bounded to $[-1,1]$, with no constraint coupling them to keep the azimuthal profile non-negative.

The model is fit by maximizing the normalized cross-correlation between model and image via adaptive differential evolution. The residual divergence \texttt{divmin} measures how well the $m$-ring describes the image. It characterizes the fit rather than the source, so it is never used as a predictor; it serves only as the quality cut of \S\ref{sec:cuts}.

From the fit, we derive the ring geometry (radius, width, ellipticity, floor, position angle, centroid offset). The fit returns the complex intensity modes $I_{b1}$ and $I_{b2}$ of Equation~\eqref{eq:Ibm} directly. We record their amplitudes and phases, the total-intensity analogues of the polarimetric $\beta$ modes. In the fiducial analysis, only rotation-invariant phases enter: $\angle\langle\beta_2\rangle$, $\angle\langle\beta_0\rangle-2\angle\langle\beta_1\rangle$, and $\angle I_{b2}-2\angle I_{b1}$. The phases $\angle\langle\beta_1\rangle$ and $\angle I_{b1}$ and the ring position angle are used only when the source orientation is known (Table~\ref{tab:orient}). The polarimetric and intensity observables constitute the feature vector used for parameter recovery as summarized in Table~\ref{tab:obs}.

With only the $m=1$ mode, Equation~\eqref{eq:mring} reads $I_\mathrm{ring}(\varphi)\propto1+2|I_{b1}|\cos(\varphi+\angle
I_{b1})$, whose minimum is $1-2|I_{b1}|$. Thus, the profile is non-negative only for
$|I_{b1}|\le1/2$. In other words, a single mode cannot concentrate more than about half the
ring flux into a quarter of its circumference.
Evaluating the brightness profile with $I_{b2}$ included, we find it dips negative for $53\%$ of the models
passing our cuts (median minimum $-0.04$ in units of the mean ring brightness, $-1.18$ at the
5th percentile). The failures track azimuthal structure sharper than two cosines can
represent: $15\%$ for face-on MADs but $59\%$ edge-on, where the Doppler crescent is narrow; $58\%$ of face-on SANEs and $96\%$ edge-on, where the emission is patchy and turbulent. Within each cell, the fraction of failures grows with accretion rate as the image ceases to resemble a
clean photon ring. Unable to sharpen the profile, the fit compensates with amplitude.

\section{Epoch-averaging of the two-feature planes} \label{app:scattern}
\begin{figure*}[htbp]
  \centering
  \includegraphics[width=0.82\textwidth]{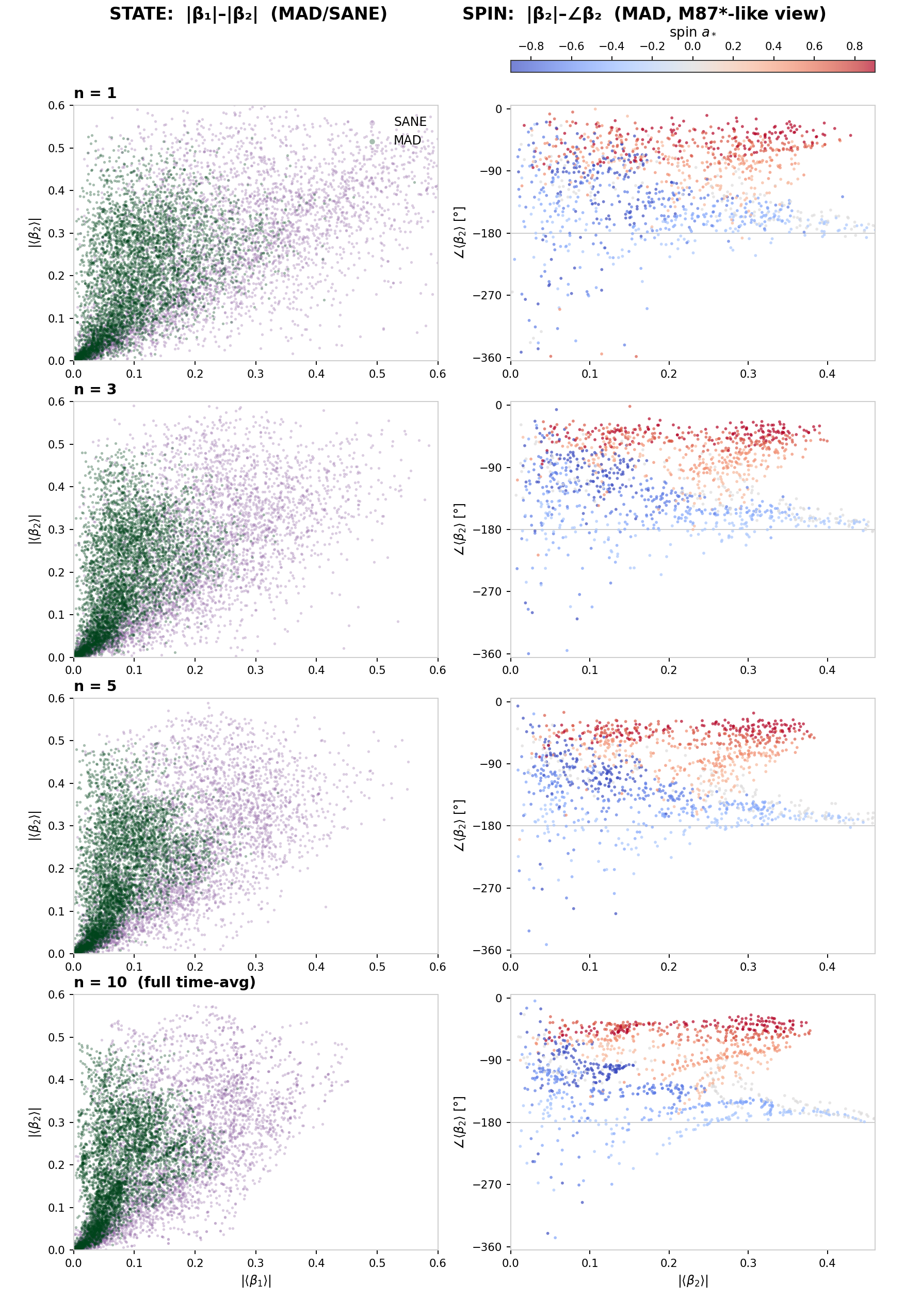}  
  \caption{Left column: the state plane $(|\langle\beta_1\rangle|,|\langle\beta_2\rangle|)$ colored by accretion state (MAD green, SANE purple). Right column: the spin plane $(|\langle\beta_2\rangle|,\angle\langle\beta_2\rangle)$ of Figure~\ref{fig:spinbyeye}, for face-on MADs viewed with the spin pointing away from the observer ($i=17^\circ$ for $a_*<0$, $163^\circ$ for $a_*\geq0$), colored by true spin. Rows show $n = 1, 3, 5, 10$ averaged snapshots. Each point is one model with its modes coherently averaged over a random $n$-snapshot subset.}
  \label{fig:scattern}
\end{figure*}

The two-feature observable clouds sharpen as more epochs are averaged (Figure~\ref{fig:scattern}). As $n$ grows, the turbulent scatter averages down as $\sim1/\sqrt{n}$. The states separate (left) and the spin bands tighten toward their $n=10$ time-averaged values (right).

\section{Phase combinations invariant to rotation and Faraday screens} \label{app:invariants}
Under a
rotation of the image by $\theta$ on the sky, $\beta_m\to\beta_m e^{-i(m-2)\theta}$, so a
linear combination $\sum_m c_m\angle\beta_m$ is unchanged by rotation when
\begin{equation}
    \sum_m c_m\,(m-2) = 0.
\end{equation}
A uniform external Faraday screen sends $P\to Pe^{2i\Delta\chi}$, shifting every mode phase
by the same $2\Delta\chi$ while leaving all amplitudes untouched, so the combination is
unchanged by the screen when
\begin{equation}
    \sum_m c_m = 0.
\end{equation} 
Restricted to $m\le2$, the two conditions have a unique solution up to overall scale,
$(c_0,c_1,c_2)=(1,-2,1)$. The phase we use, $\angle\langle\beta_2\rangle$, satisfies the
first but not the second: it is unchanged by rotation but displaced by a screen. 

Table~\ref{tab:invariants} gives out-of-fold spin $R^2$ (random 5-fold) for these combinations within each regime. In the Faraday-thin face-on MAD cell, where $\angle\langle\beta_2\rangle$ alone reaches $R^2=0.65$, the doubly invariant combination
scores $-0.02$. This implies that robustness to the Faraday screen costs the entire spin signal. Edge-on, the loss is partial ($0.52$ against $0.80$), but the face-on cell is the one that matters for M87* and for the nearly face-on sources the EHT has imaged.

The combination $\angle\langle\beta_0\rangle-2\angle\langle\beta_1\rangle$, which is invariant under rotation but not the Faraday screen, scores $R^2=0.004$
in the same Faraday-thin, face-on MAD cell. This implies that the $\beta_0$ and $\beta_1$ phases carry almost no spin information to begin with. Also, the
low-order modes differ in stability. Over our averaging window for MADs, the coherence
fraction $|\langle\beta\rangle|/\langle|\beta|\rangle$ is $0.96$ for $\beta_2$ but only
$0.71$ for $\beta_1$. Canceling the screen therefore requires injecting two noisier phases
that overwhelm the one informative phase, which may also be why rotation-invariant combinations
never appear among the leading features of Table~\ref{tab:imp_full}.

\begin{table}[t]
\centering
\caption{Out-of-sample spin $R^2$ (random 5-fold) for phase combinations within each
regime. Rot.\ denotes invariance under image rotation, scr.\ under a uniform external
Faraday screen.\label{tab:invariants}}
\begin{tabular}{lccccc}
\toprule
 & & $\angle\langle\beta_2\rangle$ & $\angle\langle\beta_0\rangle-2\angle\langle\beta_1\rangle$ &
 $\angle\langle\beta_0\rangle-2\angle\langle\beta_1\rangle+\angle\langle\beta_2\rangle$ & $\angle\langle\beta_2\rangle$, $|\langle\beta_2\rangle|$ \\
cell & $n$ & (rot.) & (rot.) & (rot.\ $+$ scr.) & (rot.) \\
\midrule
MAD face-on, Faraday-thin  & 1122 & 0.649 & $0.004$  & $-0.024$ & 0.960 \\
MAD edge-on, Faraday-thin  & 1021 & 0.796 & $0.200$  & $0.517$  & 0.932 \\
SANE face-on, Faraday-thin &  268 & 0.870 & $-0.225$ & $-0.158$ & 0.890 \\
MAD, all                   & 3327 & 0.401 & $0.049$  & $0.065$  & 0.697 \\
All models                 & 5384 & 0.207 & $0.010$  & $0.019$  & 0.429 \\
\bottomrule
\end{tabular}
\end{table}

\section{Grouped cross-validation} \label{app:grouped}

Under the grouped split of \S\ref{sec:cv}, each of the 18 GRMHD runs (accretion state $\times$ spin) is held out in turn, so a test model is never scored by a regressor that has seen its own turbulent realization. The accretion state survives essentially intact, with AUC falling only from $1.000$ to $0.996$: the states are separable independently of the particular turbulent realization (\S\ref{sec:accretionstate}). The Eddington ratio falls modestly ($R^2_{\log} = 0.869$ to $0.810$), and inclination falls sharply ($R^2 = 0.760$ to $0.302$). Both of these vary within each run, since they are imposed at the imaging stage.

For spin, the grouped comparison is confounded. Each spin appears in only one run per state, so holding out a group deletes every example of that spin within that state. The regressor must then extrapolate across the spin axis as well as work without the realization, and the resulting $R^2 = 0.642$, against $0.892$ under random 5-fold, is a conservative floor. The confound is unavoidable because a turbulent realization cannot be removed without also removing a (state, spin) cell.

\bibliography{bhex, non_ads}

@ARTICLE{2026ApJ..1010...25B,
       author = {{Bernshteyn}, Vadim and {Palumbo}, Daniel C.~M. and {Chang}, Dominic and {Nguyen}, Tintin},
        title = "{Polarimetry of Black Hole Spin and Axisymmetric Emission Geometry}",
      journal = {\apj},
         year = 2026,
        month = oct,
       volume = {1010},
       number = {1},
          eid = {25},
        pages = {25},
          doi = {10.3847/1538-4357/aea49f},
archivePrefix = {arXiv},
       eprint = {2610.03943},
 primaryClass = {astro-ph.HE},
       adsurl = {https://scixplorer.org/abs/2026ApJ..1010...25B}
}

@ARTICLE{2026PASP..138i4102A,
       author = {{Akiyama}, Yuto and {Akiyama}, Kazunori and {Pesce}, Dominic W. and {Palumbo}, Daniel C.~M. and {Ricarte}, Angelo and {Tiede}, Paul and {Martinez}, Marvin N. and {Yoshida}, Hikaru and {Broderick}, Avery E. and {Higuchi}, Aya E. and et al.},
        title = "{Resolving Nearby Supermassive Black Holes with the Black Hole Explorer}",
      journal = {\pasp},
         year = 2026,
        month = sep,
       volume = {138},
       number = {9},
          eid = {094102},
        pages = {094102},
          doi = {10.1088/1538-3873/ae9ca4},
archivePrefix = {arXiv},
       eprint = {2608.16983},
 primaryClass = {astro-ph.HE},
       adsurl = {https://scixplorer.org/abs/2026PASP..138i4102A}
}

@ARTICLE{2026ApJ..1000..231B,
       author = {{Bernshteyn}, Vadim and {Conroy}, Nicholas S. and {Baub{\"o}ck}, Michi and {Tiede}, Paul and {Joshi}, Abhishek V. and {Prather}, Ben S. and {Gammie}, Charles F. and {The Event Horizon Telescope Collaboration} and {Akiyama}, Kazunori and {Albentosa-Ru{\'\i}z}, Ezequiel and et al.},
        title = "{Ring Asymmetry and Spin in M87*}",
      journal = {\apj},
         year = 2026,
        month = apr,
       volume = {1000},
       number = {2},
          eid = {231},
        pages = {231},
          doi = {10.3847/1538-4357/ae34af},
archivePrefix = {arXiv},
       eprint = {2601.00394},
 primaryClass = {astro-ph.HE},
       adsurl = {https://scixplorer.org/abs/2026ApJ..1000..231B}
}

@ARTICLE{2026arXiv260326777T,
       author = {{Tu}, Renbo and {SaraerToosi}, Ali and {Conroy}, Nicholas S. and {Pekhimenko}, Gennady and {Levis}, Aviad},
        title = "{BHCast: Unlocking Black Hole Plasma Dynamics from a Single Blurry Image with Long-Term Forecasting}",
      journal = {arXiv e-prints},
         year = 2026,
        month = mar,
          eid = {arXiv:2603.26777},
        pages = {arXiv:2603.26777},
          doi = {10.48550/arXiv.2603.26777},
archivePrefix = {arXiv},
       eprint = {2603.26777},
 primaryClass = {cs.CV},
       adsurl = {https://scixplorer.org/abs/2026arXiv260326777T}
}

@ARTICLE{2026ApJ...997..113W,
       author = {{Wong}, George N. and {Chael}, Andrew and {Lupsasca}, Alexandru and {Quataert}, Eliot},
        title = "{Black Hole Polarimetry. II. The Connection between Spin and Polarization}",
      journal = {\apj},
         year = 2026,
        month = jan,
       volume = {997},
       number = {1},
          eid = {113},
        pages = {113},
          doi = {10.3847/1538-4357/ae20f3},
archivePrefix = {arXiv},
       eprint = {2509.22639},
 primaryClass = {astro-ph.HE},
       adsurl = {https://scixplorer.org/abs/2026ApJ...997..113W}
}

@ARTICLE{2025A&A...704A..91E,
       author = {{Event Horizon Telescope Collaboration} and {Akiyama}, Kazunori and {Albentosa-Ru{\'\i}z}, Ezequiel and {Alberdi}, Antxon and {Alef}, Walter and {Algaba}, Juan Carlos and {Anantua}, Richard and {Asada}, Keiichi and {Azulay}, Rebecca and {Bach}, Uwe and et al.},
        title = "{Horizon-scale variability of M87* from 2017─2021 EHT observations}",
      journal = {\aap},
         year = 2025,
        month = dec,
       volume = {704},
          eid = {A91},
        pages = {A91},
          doi = {10.1051/0004-6361/202555855},
archivePrefix = {arXiv},
       eprint = {2509.24593},
 primaryClass = {astro-ph.HE},
       adsurl = {https://scixplorer.org/abs/2025A&A...704A..91E}
}

@ARTICLE{2025A&A...698A..62J,
       author = {{Janssen}, M. and {Chan}, C.-k. and {Davelaar}, J. and {Wielgus}, M.},
        title = "{Deep learning inference with the Event Horizon Telescope: III. ZINGULARITY results from the 2017 observations and predictions for future array expansions}",
      journal = {\aap},
         year = 2025,
        month = jun,
       volume = {698},
          eid = {A62},
        pages = {A62},
          doi = {10.1051/0004-6361/202553786},
archivePrefix = {arXiv},
       eprint = {2506.13877},
 primaryClass = {astro-ph.HE},
       adsurl = {https://scixplorer.org/abs/2025A&A...698A..62J}
}

@ARTICLE{2025ApJ...985...41Z,
       author = {{Zhang}, Xinyue Alice and {Ricarte}, Angelo and {Pesce}, Dominic W. and {Johnson}, Michael D. and {Nagar}, Neil and {Narayan}, Ramesh and {Ramakrishnan}, Venkatessh and {Doeleman}, Sheperd and {Palumbo}, Daniel C.~M.},
        title = "{Accessing a New Population of Supermassive Black Holes with Extensions to the Event Horizon Telescope}",
      journal = {\apj},
         year = 2025,
        month = may,
       volume = {985},
       number = {1},
          eid = {41},
        pages = {41},
          doi = {10.3847/1538-4357/adbd45},
archivePrefix = {arXiv},
       eprint = {2406.17754},
 primaryClass = {astro-ph.HE},
       adsurl = {https://scixplorer.org/abs/2025ApJ...985...41Z}
}

@ARTICLE{2025A&A...696A..10A,
       author = {{Antonopoulou}, Eleni and {Loules}, Argyrios and {Nathanail}, Antonios},
        title = "{Magnetically arrested disk flux eruption events to describe SgrA* flares}",
      journal = {\aap},
         year = 2025,
        month = apr,
       volume = {696},
          eid = {A10},
        pages = {A10},
          doi = {10.1051/0004-6361/202453456},
archivePrefix = {arXiv},
       eprint = {2501.07521},
 primaryClass = {astro-ph.HE},
       adsurl = {https://scixplorer.org/abs/2025A&A...696A..10A}
}

@ARTICLE{2025ApJ...980..136R,
       author = {{Ricarte}, Angelo and {Natarajan}, Priyamvada and {Narayan}, Ramesh and {Palumbo}, Daniel C.~M.},
        title = "{Multimessenger Probes of Supermassive Black Hole Spin Evolution}",
      journal = {\apj},
         year = 2025,
        month = feb,
       volume = {980},
       number = {1},
          eid = {136},
        pages = {136},
          doi = {10.3847/1538-4357/ad9ea9},
archivePrefix = {arXiv},
       eprint = {2410.07477},
 primaryClass = {astro-ph.HE},
       adsurl = {https://scixplorer.org/abs/2025ApJ...980..136R}
}

@ARTICLE{2025A&A...693A.265E,
       author = {{Event Horizon Telescope Collaboration} and {Akiyama}, Kazunori and {Albentosa-Ru{\'\i}z}, Ezequiel and {Alberdi}, Antxon and {Alef}, Walter and {Algaba}, Juan Carlos and {Anantua}, Richard and {Asada}, Keiichi and {Azulay}, Rebecca and {Bach}, Uwe and et al.},
        title = "{The persistent shadow of the supermassive black hole of M87: II. Model comparisons and theoretical interpretations}",
      journal = {\aap},
         year = 2025,
        month = jan,
       volume = {693},
          eid = {A265},
        pages = {A265},
          doi = {10.1051/0004-6361/202451296},
       adsurl = {https://scixplorer.org/abs/2025A&A...693A.265E}
}

@INPROCEEDINGS{2024evn..conf...75N,
       author = {{Nair}, Dhanya G. and {Nagar}, Neil M. and {Ramakrishnan}, Venkatessh and {Wielgus}, Maciek and {Arratia}, Vicente and {Krichbaum}, Thomas P. and {Zhang}, Xinyue A. and {Ricarte}, Angelo and {Silpa}, S. and {Hernandez-Y{\'e}venes}, Joaqu{\'\i}n and et al.},
        title = "{Demographics of black holes at <100 Rg scales: accretion flows, jets, and shadows}",
    booktitle = {Proceedings of the 16th EVN Symposium},
         year = 2024,
       editor = {{Ros}, E. and {Benke}, P. and {Dzib}, S.~A. and {Rottmann}, I. and {Zensus}, J.~A.},
        month = sep,
        pages = {75-84},
          doi = {10.48550/arXiv.2412.20276},
archivePrefix = {arXiv},
       eprint = {2412.20276},
 primaryClass = {astro-ph.GA},
       adsurl = {https://scixplorer.org/abs/2024evn..conf...75N}
}

@ARTICLE{2024ApJ...972..135J,
       author = {{Joshi}, Abhishek V. and {Prather}, Cora and {Chan}, Chi-kwan and {Wielgus}, Maciek and {Gammie}, Charles F.},
        title = "{Circular Polarization of Simulated Images of Black Holes}",
      journal = {\apj},
         year = 2024,
        month = sep,
       volume = {972},
       number = {2},
          eid = {135},
        pages = {135},
          doi = {10.3847/1538-4357/ad5b51},
archivePrefix = {arXiv},
       eprint = {2406.15653},
 primaryClass = {astro-ph.HE},
       adsurl = {https://scixplorer.org/abs/2024ApJ...972..135J}
}

@ARTICLE{2024A&A...688L..12V,
       author = {{von Fellenberg}, S.~D. and {Witzel}, G. and {Bauboeck}, M. and {Chung}, H.-H. and {Marchili}, N. and {Martinez}, G. and {Sadun-Bordoni}, M. and {Bourdarot}, G. and {Do}, T. and {Drescher}, A. and et al.},
        title = "{General relativistic effects and the near-infrared variability of Sgr A*. II. A systematic approach to temporal asymmetry}",
      journal = {\aap},
         year = 2024,
        month = aug,
       volume = {688},
          eid = {L12},
        pages = {L12},
          doi = {10.1051/0004-6361/202451146},
archivePrefix = {arXiv},
       eprint = {2407.07091},
 primaryClass = {astro-ph.HE},
       adsurl = {https://scixplorer.org/abs/2024A&A...688L..12V}
}

@INPROCEEDINGS{2024SPIE13092E..2DJ,
       author = {{Johnson}, Michael D. and {Akiyama}, Kazunori and {Baturin}, Rebecca and {Bilyeu}, Bryan and {Blackburn}, Lindy and {Boroson}, Don and {C{\'a}rdenas-Avenda{\~n}o}, Alejandro and {Chael}, Andrew and {Chan}, Chi-kwan and {Chang}, Dominic and et al.},
        title = "{The Black Hole Explorer: motivation and vision}",
    booktitle = {Space Telescopes and Instrumentation 2024: Optical, Infrared, and Millimeter Wave},
         year = 2024,
       editor = {{Coyle}, Laura E. and {Matsuura}, Shuji and {Perrin}, Marshall D.},
       series = {Society of Photo-Optical Instrumentation Engineers (SPIE) Conference Series},
       volume = {13092},
        month = aug,
          eid = {130922D},
        pages = {130922D},
          doi = {10.1117/12.3019835},
archivePrefix = {arXiv},
       eprint = {2406.12917},
 primaryClass = {astro-ph.IM},
       adsurl = {https://scixplorer.org/abs/2024SPIE13092E..2DJ}
}

@ARTICLE{2024ApJ...964L..26E,
       author = {{Event Horizon Telescope Collaboration} and {Akiyama}, Kazunori and {Alberdi}, Antxon and {Alef}, Walter and {Algaba}, Juan Carlos and {Anantua}, Richard and {Asada}, Keiichi and {Azulay}, Rebecca and {Bach}, Uwe and {Baczko}, Anne-Kathrin and et al.},
        title = "{First Sagittarius A* Event Horizon Telescope Results. VIII. Physical Interpretation of the Polarized Ring}",
      journal = {\apjl},
         year = 2024,
        month = apr,
       volume = {964},
       number = {2},
          eid = {L26},
        pages = {L26},
          doi = {10.3847/2041-8213/ad2df1},
       adsurl = {https://scixplorer.org/abs/2024ApJ...964L..26E}
}

@ARTICLE{2024A&A...681A..79E,
       author = {{Event Horizon Telescope Collaboration} and {Akiyama}, Kazunori and {Alberdi}, Antxon and {Alef}, Walter and {Algaba}, Juan Carlos and {Anantua}, Richard and {Asada}, Keiichi and {Azulay}, Rebecca and {Bach}, Uwe and {Baczko}, Anne-Kathrin and et al.},
        title = "{The persistent shadow of the supermassive black hole of M 87. I. Observations, calibration, imaging, and analysis}",
      journal = {\aap},
         year = 2024,
        month = jan,
       volume = {681},
          eid = {A79},
        pages = {A79},
          doi = {10.1051/0004-6361/202347932},
       adsurl = {https://scixplorer.org/abs/2024A&A...681A..79E}
}

@ARTICLE{2023ApJ...957L..20E,
       author = {{Event Horizon Telescope Collaboration} and {Akiyama}, Kazunori and {Alberdi}, Antxon and {Alef}, Walter and {Algaba}, Juan Carlos and {Anantua}, Richard and {Asada}, Keiichi and {Azulay}, Rebecca and {Bach}, Uwe and {Baczko}, Anne-Kathrin and et al.},
        title = "{First M87 Event Horizon Telescope Results. IX. Detection of Near-horizon Circular Polarization}",
      journal = {\apjl},
         year = 2023,
        month = nov,
       volume = {957},
       number = {2},
          eid = {L20},
        pages = {L20},
          doi = {10.3847/2041-8213/acff70},
archivePrefix = {arXiv},
       eprint = {2311.10976},
 primaryClass = {astro-ph.HE},
       adsurl = {https://scixplorer.org/abs/2023ApJ...957L..20E}
}

@ARTICLE{2023ApJ...958...65C,
       author = {{Chael}, Andrew and {Lupsasca}, Alexandru and {Wong}, George N. and {Quataert}, Eliot},
        title = "{Black Hole Polarimetry I. A Signature of Electromagnetic Energy Extraction}",
      journal = {\apj},
         year = 2023,
        month = nov,
       volume = {958},
       number = {1},
          eid = {65},
        pages = {65},
          doi = {10.3847/1538-4357/acf92d},
archivePrefix = {arXiv},
       eprint = {2307.06372},
 primaryClass = {astro-ph.HE},
       adsurl = {https://scixplorer.org/abs/2023ApJ...958...65C}
}

@ARTICLE{2023ApJ...950...35P,
       author = {{Prather}, Cora and {Dexter}, Jason and {Moscibrodzka}, Monika and {Pu}, Hung-Yi and {Bronzwaer}, Thomas and {Davelaar}, Jordy and {Younsi}, Ziri and {Gammie}, Charles F. and {Gold}, Roman and {Wong}, George N. and et al.},
        title = "{Comparison of Polarized Radiative Transfer Codes Used by the EHT Collaboration}",
      journal = {\apj},
         year = 2023,
        month = jun,
       volume = {950},
       number = {1},
          eid = {35},
        pages = {35},
          doi = {10.3847/1538-4357/acc586},
archivePrefix = {arXiv},
       eprint = {2303.12004},
 primaryClass = {astro-ph.HE},
       adsurl = {https://scixplorer.org/abs/2023ApJ...950...35P}
}

@ARTICLE{2023ApJ...950...38E,
       author = {{Emami}, Razieh and {Ricarte}, Angelo and {Wong}, George N. and {Palumbo}, Daniel and {Chang}, Dominic and {Doeleman}, Sheperd S. and {Broderick}, Avery E. and {Narayan}, Ramesh and {Wielgus}, Maciek and {Blackburn}, Lindy and et al.},
        title = "{Unraveling Twisty Linear Polarization Morphologies in Black Hole Images}",
      journal = {\apj},
         year = 2023,
        month = jun,
       volume = {950},
       number = {1},
          eid = {38},
        pages = {38},
          doi = {10.3847/1538-4357/acc8cd},
archivePrefix = {arXiv},
       eprint = {2210.01218},
 primaryClass = {astro-ph.GA},
       adsurl = {https://scixplorer.org/abs/2023ApJ...950...38E}
}

@ARTICLE{2023MNRAS.520.4867Q,
       author = {{Qiu}, Richard and {Ricarte}, Angelo and {Narayan}, Ramesh and {Wong}, George N. and {Chael}, Andrew and {Palumbo}, Daniel},
        title = "{Using Machine Learning to link black hole accretion flows with spatially resolved polarimetric observables}",
      journal = {\mnras},
         year = 2023,
        month = apr,
       volume = {520},
       number = {4},
        pages = {4867-4888},
          doi = {10.1093/mnras/stad466},
archivePrefix = {arXiv},
       eprint = {2212.04852},
 primaryClass = {astro-ph.HE},
       adsurl = {https://scixplorer.org/abs/2023MNRAS.520.4867Q}
}

@ARTICLE{2023Galax..11....6R,
       author = {{Ricarte}, Angelo and {Tiede}, Paul and {Emami}, Razieh and {Tamar}, Aditya and {Natarajan}, Priyamvada},
        title = "{The ngEHT's Role in Measuring Supermassive Black Hole Spins}",
      journal = {Galaxies},
         year = 2023,
        month = jan,
       volume = {11},
       number = {1},
          eid = {6},
        pages = {6},
          doi = {10.3390/galaxies11010006},
archivePrefix = {arXiv},
       eprint = {2211.03910},
 primaryClass = {astro-ph.HE},
       adsurl = {https://scixplorer.org/abs/2023Galax..11....6R}
}

@ARTICLE{2022ApJ...941L..12R,
       author = {{Ricarte}, Angelo and {Palumbo}, Daniel C.~M. and {Narayan}, Ramesh and {Roelofs}, Freek and {Emami}, Razieh},
        title = "{Observational Signatures of Frame Dragging in Strong Gravity}",
      journal = {\apjl},
         year = 2022,
        month = dec,
       volume = {941},
       number = {1},
          eid = {L12},
        pages = {L12},
          doi = {10.3847/2041-8213/aca087},
archivePrefix = {arXiv},
       eprint = {2211.01810},
 primaryClass = {gr-qc},
       adsurl = {https://scixplorer.org/abs/2022ApJ...941L..12R}
}

@ARTICLE{2022A&A...665L...6W,
       author = {{Wielgus}, M. and {Moscibrodzka}, M. and {Vos}, J. and {Gelles}, Z. and {Mart{\'\i}-Vidal}, I. and {Farah}, J. and {Marchili}, N. and {Goddi}, C. and {Messias}, H.},
        title = "{Orbital motion near Sagittarius A$^{*}$ . Constraints from polarimetric ALMA observations}",
      journal = {\aap},
         year = 2022,
        month = sep,
       volume = {665},
          eid = {L6},
        pages = {L6},
          doi = {10.1051/0004-6361/202244493},
archivePrefix = {arXiv},
       eprint = {2209.09926},
 primaryClass = {astro-ph.HE},
       adsurl = {https://scixplorer.org/abs/2022A&A...665L...6W}
}

@ARTICLE{2022JOSS....7.4457T,
       author = {{Tiede}, Paul},
        title = "{Comrade: Composable Modeling of Radio Emission}",
      journal = {The Journal of Open Source Software},
         year = 2022,
        month = aug,
       volume = {7},
       number = {76},
          eid = {4457},
        pages = {4457},
          doi = {10.21105/joss.04457},
       adsurl = {https://scixplorer.org/abs/2022JOSS....7.4457T}
}

@ARTICLE{2022ApJ...930L..12E,
       author = {{Event Horizon Telescope Collaboration} and {Akiyama}, Kazunori and {Alberdi}, Antxon and {Alef}, Walter and {Algaba}, Juan Carlos and {Anantua}, Richard and {Asada}, Keiichi and {Azulay}, Rebecca and {Bach}, Uwe and {Baczko}, Anne-Kathrin and et al.},
        title = "{First Sagittarius A* Event Horizon Telescope Results. I. The Shadow of the Supermassive Black Hole in the Center of the Milky Way}",
      journal = {\apjl},
         year = 2022,
        month = may,
       volume = {930},
       number = {2},
          eid = {L12},
        pages = {L12},
          doi = {10.3847/2041-8213/ac6674},
archivePrefix = {arXiv},
       eprint = {2311.08680},
 primaryClass = {astro-ph.HE},
       adsurl = {https://scixplorer.org/abs/2022ApJ...930L..12E}
}

@ARTICLE{2022MNRAS.511.3795N,
       author = {{Narayan}, Ramesh and {Chael}, Andrew and {Chatterjee}, Koushik and {Ricarte}, Angelo and {Curd}, Brandon},
        title = "{Jets in magnetically arrested hot accretion flows: geometry, power, and black hole spin-down}",
      journal = {\mnras},
         year = 2022,
        month = apr,
       volume = {511},
       number = {3},
        pages = {3795-3813},
          doi = {10.1093/mnras/stac285},
archivePrefix = {arXiv},
       eprint = {2108.12380},
 primaryClass = {astro-ph.HE},
       adsurl = {https://scixplorer.org/abs/2022MNRAS.511.3795N}
}

@ARTICLE{2022ApJ...925..122T,
       author = {{Tiede}, Paul and {Broderick}, Avery E. and {Palumbo}, Daniel C.~M.},
        title = "{Variational Image Feature Extraction for the Event Horizon Telescope}",
      journal = {\apj},
         year = 2022,
        month = feb,
       volume = {925},
       number = {2},
          eid = {122},
        pages = {122},
          doi = {10.3847/1538-4357/ac3a6b},
archivePrefix = {arXiv},
       eprint = {2012.07889},
 primaryClass = {astro-ph.IM},
       adsurl = {https://scixplorer.org/abs/2022ApJ...925..122T}
}

@ARTICLE{2022ApJ...924...46M,
       author = {{Medeiros}, Lia and {Chan}, Chi-Kwan and {Narayan}, Ramesh and {{\"O}zel}, Feryal and {Psaltis}, Dimitrios},
        title = "{Brightness Asymmetry of Black Hole Images as a Probe of Observer Inclination}",
      journal = {\apj},
         year = 2022,
        month = jan,
       volume = {924},
       number = {2},
          eid = {46},
        pages = {46},
          doi = {10.3847/1538-4357/ac33a7},
archivePrefix = {arXiv},
       eprint = {2105.03424},
 primaryClass = {astro-ph.HE},
       adsurl = {https://scixplorer.org/abs/2022ApJ...924...46M}
}

@ARTICLE{2022A&A...657L..12G,
       author = {{GRAVITY Collaboration} and {Abuter}, R. and {Aimar}, N. and {Amorim}, A. and {Ball}, J. and {Baub{\"o}ck}, M. and {Berger}, J.~P. and {Bonnet}, H. and {Bourdarot}, G. and {Brandner}, W. and et al.},
        title = "{Mass distribution in the Galactic Center based on interferometric astrometry of multiple stellar orbits}",
      journal = {\aap},
         year = 2022,
        month = jan,
       volume = {657},
          eid = {L12},
        pages = {L12},
          doi = {10.1051/0004-6361/202142465},
archivePrefix = {arXiv},
       eprint = {2112.07478},
 primaryClass = {astro-ph.GA},
       adsurl = {https://scixplorer.org/abs/2022A&A...657L..12G}
}

@ARTICLE{2021MNRAS.505..523R,
       author = {{Ricarte}, Angelo and {Qiu}, Richard and {Narayan}, Ramesh},
        title = "{Black hole magnetic fields and their imprint on circular polarization images}",
      journal = {\mnras},
         year = 2021,
        month = jul,
       volume = {505},
       number = {1},
        pages = {523-539},
          doi = {10.1093/mnras/stab1289},
archivePrefix = {arXiv},
       eprint = {2104.11301},
 primaryClass = {astro-ph.HE},
       adsurl = {https://scixplorer.org/abs/2021MNRAS.505..523R}
}

@ARTICLE{2021ApJ...910L..14G,
       author = {{Goddi}, Ciriaco and {Mart{\'\i}-Vidal}, Iv{\'a}n and {Messias}, Hugo and {Bower}, Geoffrey C. and {Broderick}, Avery E. and {Dexter}, Jason and {Marrone}, Daniel P. and {Moscibrodzka}, Monika and {Nagai}, Hiroshi and {Algaba}, Juan Carlos and et al.},
        title = "{Polarimetric Properties of Event Horizon Telescope Targets from ALMA}",
      journal = {\apjl},
         year = 2021,
        month = mar,
       volume = {910},
       number = {1},
          eid = {L14},
        pages = {L14},
          doi = {10.3847/2041-8213/abee6a},
archivePrefix = {arXiv},
       eprint = {2105.02272},
 primaryClass = {astro-ph.GA},
       adsurl = {https://scixplorer.org/abs/2021ApJ...910L..14G}
}

@ARTICLE{2021ApJ...910L..12E,
       author = {{Event Horizon Telescope Collaboration} and {Akiyama}, Kazunori and {Algaba}, Juan Carlos and {Alberdi}, Antxon and {Alef}, Walter and {Anantua}, Richard and {Asada}, Keiichi and {Azulay}, Rebecca and {Baczko}, Anne-Kathrin and {Ball}, David and et al.},
        title = "{First M87 Event Horizon Telescope Results. VII. Polarization of the Ring}",
      journal = {\apjl},
         year = 2021,
        month = mar,
       volume = {910},
       number = {1},
          eid = {L12},
        pages = {L12},
          doi = {10.3847/2041-8213/abe71d},
archivePrefix = {arXiv},
       eprint = {2105.01169},
 primaryClass = {astro-ph.HE},
       adsurl = {https://scixplorer.org/abs/2021ApJ...910L..12E}
}

@ARTICLE{2021ApJ...910L..13E,
       author = {{Event Horizon Telescope Collaboration} and {Akiyama}, Kazunori and {Algaba}, Juan Carlos and {Alberdi}, Antxon and {Alef}, Walter and {Anantua}, Richard and {Asada}, Keiichi and {Azulay}, Rebecca and {Baczko}, Anne-Kathrin and {Ball}, David and et al.},
        title = "{First M87 Event Horizon Telescope Results. VIII. Magnetic Field Structure near The Event Horizon}",
      journal = {\apjl},
         year = 2021,
        month = mar,
       volume = {910},
       number = {1},
          eid = {L13},
        pages = {L13},
          doi = {10.3847/2041-8213/abe4de},
archivePrefix = {arXiv},
       eprint = {2105.01173},
 primaryClass = {astro-ph.HE},
       adsurl = {https://scixplorer.org/abs/2021ApJ...910L..13E}
}

@ARTICLE{2020MNRAS.498.5468R,
       author = {{Ricarte}, Angelo and {Prather}, Ben S. and {Wong}, George N. and {Narayan}, Ramesh and {Gammie}, Charles and {Johnson}, Michael D.},
        title = "{Decomposing the internal faraday rotation of black hole accretion flows}",
      journal = {\mnras},
         year = 2020,
        month = nov,
       volume = {498},
       number = {4},
        pages = {5468-5488},
          doi = {10.1093/mnras/staa2692},
archivePrefix = {arXiv},
       eprint = {2009.02369},
 primaryClass = {astro-ph.HE},
       adsurl = {https://scixplorer.org/abs/2020MNRAS.498.5468R}
}

@ARTICLE{2020ApJ...894..156P,
       author = {{Palumbo}, Daniel C.~M. and {Wong}, George N. and {Prather}, Cora},
        title = "{Discriminating Accretion States via Rotational Symmetry in Simulated Polarimetric Images of M87}",
      journal = {\apj},
         year = 2020,
        month = may,
       volume = {894},
       number = {2},
          eid = {156},
        pages = {156},
          doi = {10.3847/1538-4357/ab86ac},
archivePrefix = {arXiv},
       eprint = {2004.01751},
 primaryClass = {astro-ph.HE},
       adsurl = {https://scixplorer.org/abs/2020ApJ...894..156P}
}

@ARTICLE{2019ApJS..243...26P,
       author = {{Porth}, Oliver and {Chatterjee}, Koushik and {Narayan}, Ramesh and {Gammie}, Charles F. and {Mizuno}, Yosuke and {Anninos}, Peter and {Baker}, John G. and {Bugli}, Matteo and {Chan}, Chi-kwan and {Davelaar}, Jordy and et al.},
        title = "{The Event Horizon General Relativistic Magnetohydrodynamic Code Comparison Project}",
      journal = {\apjs},
         year = 2019,
        month = aug,
       volume = {243},
       number = {2},
          eid = {26},
        pages = {26},
          doi = {10.3847/1538-4365/ab29fd},
archivePrefix = {arXiv},
       eprint = {1904.04923},
 primaryClass = {astro-ph.HE},
       adsurl = {https://scixplorer.org/abs/2019ApJS..243...26P}
}

@ARTICLE{2019Sci...365..664D,
       author = {{Do}, Tuan and {Hees}, Aurelien and {Ghez}, Andrea and {Martinez}, Gregory D. and {Chu}, Devin S. and {Jia}, Siyao and {Sakai}, Shoko and {Lu}, Jessica R. and {Gautam}, Abhimat K. and {O'Neil}, Kelly Kosmo and et al.},
        title = "{Relativistic redshift of the star S0-2 orbiting the Galactic Center supermassive black hole}",
      journal = {Science},
         year = 2019,
        month = aug,
       volume = {365},
       number = {6454},
        pages = {664-668},
          doi = {10.1126/science.aav8137},
archivePrefix = {arXiv},
       eprint = {1907.10731},
 primaryClass = {astro-ph.GA},
       adsurl = {https://scixplorer.org/abs/2019Sci...365..664D}
}

@ARTICLE{2019ApJ...875L...1E,
       author = {{Event Horizon Telescope Collaboration} and {Akiyama}, Kazunori and {Alberdi}, Antxon and {Alef}, Walter and {Asada}, Keiichi and {Azulay}, Rebecca and {Baczko}, Anne-Kathrin and {Ball}, David and {Balokovi{\'c}}, Mislav and {Barrett}, John and et al.},
        title = "{First M87 Event Horizon Telescope Results. I. The Shadow of the Supermassive Black Hole}",
      journal = {\apjl},
         year = 2019,
        month = apr,
       volume = {875},
       number = {1},
          eid = {L1},
        pages = {L1},
          doi = {10.3847/2041-8213/ab0ec7},
archivePrefix = {arXiv},
       eprint = {1906.11238},
 primaryClass = {astro-ph.GA},
       adsurl = {https://scixplorer.org/abs/2019ApJ...875L...1E}
}

@ARTICLE{2019ApJ...875L...6E,
       author = {{Event Horizon Telescope Collaboration} and {Akiyama}, Kazunori and {Alberdi}, Antxon and {Alef}, Walter and {Asada}, Keiichi and {Azulay}, Rebecca and {Baczko}, Anne-Kathrin and {Ball}, David and {Balokovi{\'c}}, Mislav and {Barrett}, John and et al.},
        title = "{First M87 Event Horizon Telescope Results. VI. The Shadow and Mass of the Central Black Hole}",
      journal = {\apjl},
         year = 2019,
        month = apr,
       volume = {875},
       number = {1},
          eid = {L6},
        pages = {L6},
          doi = {10.3847/2041-8213/ab1141},
archivePrefix = {arXiv},
       eprint = {1906.11243},
 primaryClass = {astro-ph.GA},
       adsurl = {https://scixplorer.org/abs/2019ApJ...875L...6E}
}

@ARTICLE{2018MNRAS.478.1875J,
       author = {{Jim{\'e}nez-Rosales}, Alejandra and {Dexter}, Jason},
        title = "{The impact of Faraday effects on polarized black hole images of Sagittarius A*}",
      journal = {\mnras},
         year = 2018,
        month = aug,
       volume = {478},
       number = {2},
        pages = {1875-1883},
          doi = {10.1093/mnras/sty1210},
archivePrefix = {arXiv},
       eprint = {1805.02652},
 primaryClass = {astro-ph.HE},
       adsurl = {https://scixplorer.org/abs/2018MNRAS.478.1875J}
}

@ARTICLE{2018MNRAS.475...43M,
       author = {{Mo{\'s}cibrodzka}, M. and {Gammie}, C.~F.},
        title = "{IPOLE - semi-analytic scheme for relativistic polarized radiative transport}",
      journal = {\mnras},
         year = 2018,
        month = mar,
       volume = {475},
       number = {1},
        pages = {43-54},
          doi = {10.1093/mnras/stx3162},
archivePrefix = {arXiv},
       eprint = {1712.03057},
 primaryClass = {astro-ph.HE},
       adsurl = {https://scixplorer.org/abs/2018MNRAS.475...43M}
}

@ARTICLE{2016MNRAS.462..115D,
       author = {{Dexter}, Jason},
        title = "{A public code for general relativistic, polarised radiative transfer around spinning black holes}",
      journal = {\mnras},
         year = 2016,
        month = oct,
       volume = {462},
       number = {1},
        pages = {115-136},
          doi = {10.1093/mnras/stw1526},
archivePrefix = {arXiv},
       eprint = {1602.03184},
 primaryClass = {astro-ph.HE},
       adsurl = {https://scixplorer.org/abs/2016MNRAS.462..115D}
}

@ARTICLE{2016A&A...586A..38M,
       author = {{Mo{\'s}cibrodzka}, Monika and {Falcke}, Heino and {Shiokawa}, Hotaka},
        title = "{General relativistic magnetohydrodynamical simulations of the jet in M 87}",
      journal = {\aap},
         year = 2016,
        month = feb,
       volume = {586},
          eid = {A38},
        pages = {A38},
          doi = {10.1051/0004-6361/201526630},
archivePrefix = {arXiv},
       eprint = {1510.07243},
 primaryClass = {astro-ph.HE},
       adsurl = {https://scixplorer.org/abs/2016A&A...586A..38M}
}

@ARTICLE{2013MNRAS.429.3533S,
       author = {{S{\k{a}}dowski}, Aleksander and {Narayan}, Ramesh and {Tchekhovskoy}, Alexander and {Zhu}, Yucong},
        title = "{Semi-implicit scheme for treating radiation under M1 closure in general relativistic conservative fluid dynamics codes}",
      journal = {\mnras},
         year = 2013,
        month = mar,
       volume = {429},
       number = {4},
        pages = {3533-3550},
          doi = {10.1093/mnras/sts632},
archivePrefix = {arXiv},
       eprint = {1212.5050},
 primaryClass = {astro-ph.HE},
       adsurl = {https://scixplorer.org/abs/2013MNRAS.429.3533S}
}

@ARTICLE{2012MNRAS.426.3241N,
       author = {{Narayan}, Ramesh and {S{\k{a}}dowski}, Aleksander and {Penna}, Robert F. and {Kulkarni}, Akshay K.},
        title = "{GRMHD simulations of magnetized advection-dominated accretion on a non-spinning black hole: role of outflows}",
      journal = {\mnras},
         year = 2012,
        month = nov,
       volume = {426},
       number = {4},
        pages = {3241-3259},
          doi = {10.1111/j.1365-2966.2012.22002.x},
archivePrefix = {arXiv},
       eprint = {1206.1213},
 primaryClass = {astro-ph.HE},
       adsurl = {https://scixplorer.org/abs/2012MNRAS.426.3241N}
}

@ARTICLE{2011MNRAS.418L..79T,
       author = {{Tchekhovskoy}, Alexander and {Narayan}, Ramesh and {McKinney}, Jonathan C.},
        title = "{Efficient generation of jets from magnetically arrested accretion on a rapidly spinning black hole}",
      journal = {\mnras},
         year = 2011,
        month = nov,
       volume = {418},
       number = {1},
        pages = {L79-L83},
          doi = {10.1111/j.1745-3933.2011.01147.x},
archivePrefix = {arXiv},
       eprint = {1108.0412},
 primaryClass = {astro-ph.HE},
       adsurl = {https://scixplorer.org/abs/2011MNRAS.418L..79T}
}

@ARTICLE{2011JMLR...12.2825P,
       author = {{Pedregosa}, Fabian and {Varoquaux}, Ga{\"e}l and {Gramfort}, Alexandre and {Michel}, Vincent and {Thirion}, Bertrand and {Grisel}, Olivier and {Blondel}, Mathieu and {M{\"u}ller}, Andreas and {Nothman}, Joel and {Louppe}, Gilles and et al.},
        title = "{Scikit-learn: Machine Learning in Python}",
      journal = {Journal of Machine Learning Research},
         year = 2011,
        month = oct,
       volume = {12},
        pages = {2825-2830},
          doi = {10.48550/arXiv.1201.0490},
archivePrefix = {arXiv},
       eprint = {1201.0490},
 primaryClass = {cs.LG},
       adsurl = {https://scixplorer.org/abs/2011JMLR...12.2825P}
}

@ARTICLE{2011ApJ...729..119G,
       author = {{Gebhardt}, Karl and {Adams}, Joshua and {Richstone}, Douglas and {Lauer}, Tod R. and {Faber}, S.~M. and {G{\"u}ltekin}, Kayhan and {Murphy}, Jeremy and {Tremaine}, Scott},
        title = "{The Black Hole Mass in M87 from Gemini/NIFS Adaptive Optics Observations}",
      journal = {\apj},
         year = 2011,
        month = mar,
       volume = {729},
       number = {2},
          eid = {119},
        pages = {119},
          doi = {10.1088/0004-637X/729/2/119},
archivePrefix = {arXiv},
       eprint = {1101.1954},
 primaryClass = {astro-ph.CO},
       adsurl = {https://scixplorer.org/abs/2011ApJ...729..119G}
}

@ARTICLE{2005ApJ...620...69V,
       author = {{Volonteri}, Marta and {Madau}, Piero and {Quataert}, Eliot and {Rees}, Martin J.},
        title = "{The Distribution and Cosmic Evolution of Massive Black Hole Spins}",
      journal = {\apj},
         year = 2005,
        month = feb,
       volume = {620},
       number = {1},
        pages = {69-77},
          doi = {10.1086/426858},
archivePrefix = {arXiv},
       eprint = {astro-ph/0410342},
 primaryClass = {astro-ph},
       adsurl = {https://scixplorer.org/abs/2005ApJ...620...69V}
}

@ARTICLE{2003PASJ...55L..69N,
       author = {{Narayan}, Ramesh and {Igumenshchev}, Igor V. and {Abramowicz}, Marek A.},
        title = "{Magnetically Arrested Disk: an Energetically Efficient Accretion Flow}",
      journal = {\pasj},
         year = 2003,
        month = dec,
       volume = {55},
        pages = {L69-L72},
          doi = {10.1093/pasj/55.6.L69},
archivePrefix = {arXiv},
       eprint = {astro-ph/0305029},
 primaryClass = {astro-ph},
       adsurl = {https://scixplorer.org/abs/2003PASJ...55L..69N}
}

@ARTICLE{2001AnSta..2903451F,
       author = {{Friedman}, Jerome H.},
        title = "{Greedy function approximation: A gradient boosting machine.}",
      journal = {Annals of Statistics},
         year = 2001,
        month = oct,
       volume = {29},
        pages = {03451},
          doi = {10.1214/aos/1013203451},
       adsurl = {https://scixplorer.org/abs/2001AnSta..2903451F}
}

@ARTICLE{2000ApJ...539L..13G,
       author = {{Gebhardt}, Karl and {Bender}, Ralf and {Bower}, Gary and {Dressler}, Alan and {Faber}, S.~M. and {Filippenko}, Alexei V. and {Green}, Richard and {Grillmair}, Carl and {Ho}, Luis C. and {Kormendy}, John and et al.},
        title = "{A Relationship between Nuclear Black Hole Mass and Galaxy Velocity Dispersion}",
      journal = {\apjl},
         year = 2000,
        month = aug,
       volume = {539},
       number = {1},
        pages = {L13-L16},
          doi = {10.1086/312840},
archivePrefix = {arXiv},
       eprint = {astro-ph/0006289},
 primaryClass = {astro-ph},
       adsurl = {https://scixplorer.org/abs/2000ApJ...539L..13G}
}

@ARTICLE{2000ApJ...539L...9F,
       author = {{Ferrarese}, Laura and {Merritt}, David},
        title = "{A Fundamental Relation between Supermassive Black Holes and Their Host Galaxies}",
      journal = {\apjl},
         year = 2000,
        month = aug,
       volume = {539},
       number = {1},
        pages = {L9-L12},
          doi = {10.1086/312838},
archivePrefix = {arXiv},
       eprint = {astro-ph/0006053},
 primaryClass = {astro-ph},
       adsurl = {https://scixplorer.org/abs/2000ApJ...539L...9F}
}

@ARTICLE{2000ApJ...528L..13F,
       author = {{Falcke}, Heino and {Melia}, Fulvio and {Agol}, Eric},
        title = "{Viewing the Shadow of the Black Hole at the Galactic Center}",
      journal = {\apjl},
         year = 2000,
        month = jan,
       volume = {528},
       number = {1},
        pages = {L13-L16},
          doi = {10.1086/312423},
archivePrefix = {arXiv},
       eprint = {astro-ph/9912263},
 primaryClass = {astro-ph},
       adsurl = {https://scixplorer.org/abs/2000ApJ...528L..13F}
}

@ARTICLE{1996ApJ...465..327M,
       author = {{Mahadevan}, Rohan and {Narayan}, Ramesh and {Yi}, Insu},
        title = "{Harmony in Electrons: Cyclotron and Synchrotron Emission by Thermal Electrons in a Magnetic Field}",
      journal = {\apj},
         year = 1996,
        month = jul,
       volume = {465},
        pages = {327},
          doi = {10.1086/177422},
archivePrefix = {arXiv},
       eprint = {astro-ph/9601073},
 primaryClass = {astro-ph},
       adsurl = {https://scixplorer.org/abs/1996ApJ...465..327M}
}

@ARTICLE{1977MNRAS.179..433B,
       author = {{Blandford}, R.~D. and {Znajek}, R.~L.},
        title = "{Electromagnetic extraction of energy from Kerr black holes.}",
      journal = {\mnras},
         year = 1977,
        month = may,
       volume = {179},
        pages = {433-456},
          doi = {10.1093/mnras/179.3.433},
       adsurl = {https://scixplorer.org/abs/1977MNRAS.179..433B}
}

@article{Suchikova03042026,
author = {Yana Suchikova and Natalia Tsybuliak and {Teixeira da Silva}, Jaime A. and Serhii Nazarovets},
title = {GAIDeT (Generative AI Delegation Taxonomy): A taxonomy for humans to delegate tasks to generative artificial intelligence in scientific research and publishing},
journal = {Accountability in Research},
volume = {33},
number = {3},
pages = {2544331},
year = {2026},
publisher = {Taylor \& Francis},
doi = {10.1080/08989621.2025.2544331},
    note ={PMID: 40781729}

}
\bibliographystyle{aasjournalv7.1}

\end{document}